\documentclass{egpubl}
 \usepackage{tabularx}
\usepackage{xcolor}
\usepackage{colortbl}
\usepackage{booktabs}
\usepackage{amsfonts}
\usepackage{mathtools}
\usepackage{xspace} 
\usepackage{multirow}
\usepackage{booktabs}
\usepackage{tabularx}
\usepackage{array}
\JournalSubmission    
\usepackage[T1]{fontenc}
\usepackage{dfadobe}  
\usepackage{amsmath}
\usepackage{amssymb}
\usepackage{cite}  
\BibtexOrBiblatex

\electronicVersion
\PrintedOrElectronic
\usepackage{graphicx}
\ifpdf \pdfcompresslevel=9 \fi

\usepackage{egweblnk} 
\usepackage{xspace}
\usepackage{egweblnk} 
\usepackage{multirow}

\usepackage{hyperref}
\usepackage{float}
\usepackage{subcaption}

\providecommand{\Rend}{\mathcal{R}}
\providecommand{\Loss}{\mathcal{J}}
\providecommand{\ind}{\mathbf{1}}

\title[View-Consistent 3D Material Editing]%
      {View-Consistent 3D Material Editing with Physically Based Inverse Rendering}

\author[Wen Cao et al.]
{\parbox{0.98\textwidth}{\centering Wen Cao$^{1}$\orcid{0000-0002-2507-7288},
        Zeyang Huang$^{1}$\orcid{0000-0003-3945-1274}, Daniel J\"onsson$^{1}$\orcid{0000-0002-5220-633X},
      and Jonas Unger$^{1}$\orcid{0000-0002-7765-1747}%
        }%
        \\
{\parbox{0.98\textwidth}{\centering $^{1}$Media and Information Technology, Department of Science and Technology,
Link\"oping University, SE-601 74 Norrk\"oping, Sweden%
       }%
}%
\\
{\small\texttt{\{wen.cao, zeyang.huang, daniel.jonsson, jonas.unger\}@liu.se}}
}

\begin{document}


\maketitle

\begin{abstract}
We present a framework for view-consistent 3D material selection and
editing from calibrated multi-view images. We reconstruct a
UV-parameterised mesh from a signed distance field. We then use
differentiable inverse rendering with a learned material-similarity
prior to recover spatially varying base colour, metallicity, and
roughness, along with the environment illumination. The recovered
reflectance parameters serve as both editable surface attributes and
physically motivated descriptors for material grouping. Using
per-attribute similarity tolerances, we partition the shared UV atlas
into reusable material groups that can span spatially disconnected
surface regions. Once the groups are computed, a single click selects
all surface regions in the corresponding group. The resulting
selection supports persistent material edits across viewpoints without
query-dependent optimisation.

Quantitative comparisons across three prepared assets
demonstrate competitive selection accuracy, with mean
intersection over union (IoU) values ranging from
$95.78\%$ to $99.29\%$ and online click-to-mask latencies
of $1.56$--$1.72$\,ms.
Qualitative results illustrate view-consistent material editing and
relighting under novel illumination. The results show that recovered
reflectance parameters help distinguish materials and that
precomputed grouping enables fast interactive selection.
\par\smallskip
\noindent\textbf{Keywords:}
3D Material Editing, Physically Based Inverse Rendering, View-Consistent Material Selection.

\ccsdesc[300]{Computing methodologies~Rendering}
\ccsdesc[100]{Human-centered computing~Interactive systems and tools}

\printccsdesc   
\end{abstract}  

\section{Introduction}
\label{sec:introduction}

Interactive material editing on reconstructed 3D objects requires
identifying which surface regions to edit together, including regions
that are spatially disconnected or occluded in the prompt view.
An edit specified in one image should apply to all corresponding
surface regions and remain consistent across viewpoints. Identifying
these regions from appearance alone is challenging because
illumination, shadows, specular highlights, and viewing direction can
substantially alter the appearance of the same
material~\cite{10.1145/3592390,guerreroviu2025finegrained}.
Our objective is to reconstruct an editable 3D asset from
calibrated multi-view images and enable efficient,
view-consistent material selection and editing with
minimal user interaction.

Recent image-based methods recover plausible reflectance attributes
from individual images~\cite{zeng_rgbx_2024,kocsis2024iid}.
Estimates made independently for each image may vary across
viewpoints~\cite{kocsis2026iif}. Interactive material selection methods
identify regions with similar material properties within individual
images~\cite{10.1145/3592390}. For existing 3D assets,
SAMa~\cite{fischer2024sama} establishes view-consistent material
correspondences. Editing from multi-view photographs requires both
reconstructing a shared material representation and identifying the
surface regions to edit jointly.

Physically based inverse rendering (PBIR) provides a
principled approach to recovering material and illumination
parameters from observed images.
The inherent ambiguity among geometry, reflectance, and illumination
allows different parameter configurations to explain similar
observations~\cite{sun2023neuralpbir,ling2026diffusion}.
Following DiffReg~\cite{ling2026diffusion}, we incorporate
per-view material predictions as a similarity prior to
regularise material reconstruction.

The recovered physically based rendering (PBR) parameters
describe surface reflectance for rendering and serve as
physically motivated descriptors for material selection.
We use these parameters to partition the shared UV atlas
into reusable material groups before user interaction.
Per-attribute similarity tolerances for base colour,
metallicity, and roughness control the grouping granularity,
allowing regions with similar recovered reflectance
properties to share a material label regardless of their
spatial connectivity.

Once the groups are computed, a single click selects all
surface regions in the corresponding group through a direct
UV label lookup. This selection requires neither a separately
trained selection model nor query-dependent optimisation.
The resulting surface-domain mask keeps edits consistent
across viewpoints and allows the edited asset to be relit
under novel illumination.
When a target material spans multiple groups, additional
clicks can refine the selection without recomputing the
underlying material partition.

We make three contributions.
\begin{itemize}
    \item A unified framework that integrates multi-view
    inverse rendering with view-consistent 3D material
    selection and editing, using a shared UV representation
    in which recovered material parameters serve as both
    selection descriptors and editable surface attributes.

    \item A material grouping strategy that scales recovered
    base colour, metallicity, and roughness by their respective
    similarity tolerances so that disconnected surface regions
    with similar material properties can be selected together.

    \item An interaction mechanism that uses precomputed UV
    labels for single-click selection and supports refinement
    with additional clicks. Selection takes milliseconds on
    prepared assets.
\end{itemize}

We evaluate geometric reconstruction fidelity on a synthetic
object and quantitatively compare material selection accuracy
and online selection latency across three scenes.
Our approach achieves competitive selection accuracy,
with mean IoU values ranging from $95.78\%$ to $99.29\%$,
and online selection latencies of $1.56$--$1.72$\,ms
after material grouping.
A material descriptor ablation tests the contribution of
recovered PBR parameters at a fixed group count, including
cases in which the clicked surface point is occluded in
held-out views.
Qualitative results on synthetic and photographed objects
demonstrate view-consistent material editing and relighting
under novel illumination.

Additional results and an interactive web-based demonstration
supporting material selection and editing across all three
evaluated scenes are provided in the supplementary material.

\section{Related Work}
\label{sec:related_work}
Our work builds upon recent advances in neural material
estimation, physically based inverse rendering, and interactive
material selection. We review these research directions with
particular emphasis on the recovery of physically meaningful
material representations and their use in view-consistent
3D material selection and editing.

\subsection{Neural Material Estimation}

Learning-based approaches can recover spatially varying
reflectance properties from
images~\cite{noauthor_deep_nodate}.
IntrinsicDiffusion~\cite{10.1145/3641519.3657472} jointly
estimates intrinsic scene attributes, including albedo,
shading, and surface normals.
RGB$\leftrightarrow$X~\cite{zeng_rgbx_2024} and Intrinsic
Image Diffusion~\cite{kocsis2024iid} use learned
priors to infer physically interpretable scene attributes
from individual images.
DiffusionRenderer~\cite{DiffusionRenderer} combines per-view
G-buffer estimation with a learned forward rendering model
to edit appearance by changing scene attributes.
More recently, MatMart~\cite{wu2026matmart} estimates PBR
parameters from observed views, consolidates the predictions
into UV texture maps, and synthesises material properties
for unobserved surface regions.

Independent predictions of material properties can vary across
viewpoints. In our framework, per-view material predictions
guide physically based inverse rendering to recover a shared
surface representation for material grouping and editing.

\subsection{Neural Priors for Physically Based Inverse Rendering}

Physically based inverse rendering aims to recover material
and illumination parameters by minimising the discrepancy
between rendered and observed images.
The inherent ambiguity between reflectance and
illumination makes this optimisation underconstrained.
Recent approaches incorporate learned material priors to
regularise the recovery of physically meaningful reflectance
parameters.

Materialist~\cite{wang2026materialist} integrates single-image
material predictions from MatNet with differentiable rendering
to refine material properties and environment illumination.
MaterialFusion~\cite{litman2025materialfusion} incorporates
diffusion-based material priors through score distillation.
Intrinsic Image Fusion~\cite{kocsis2026iif} consolidates
uncertain per-view material predictions into a low-dimensional
parametric texture representation and refines it through
inverse path tracing.
NeuMatEx~\cite{youwang2026extractingneuralmaterialsmultiview}
combines neural material predictions with uncertainty-aware
regularisation to estimate surface reflectance.
DiffReg~\cite{ling2026diffusion} exploits learned material
similarity to regularise reflectance estimation, enabling
the reconstruction of editable PBR assets from multi-view
observations.

We adopt the reconstruction approach of DiffReg to obtain
spatially varying material parameters in a shared UV atlas.
We use the recovered parameters for rendering and relighting
and as physically motivated descriptors for material grouping.
These descriptors link physically based inverse rendering to
interactive material selection on the reconstructed surface.

\subsection{Material Selection and Editing}

Interactive material selection and editing have been
extensively investigated in image space.
Materialistic~\cite{10.1145/3592390} learns query-conditioned
material similarity to identify regions with corresponding
material properties within an image.
Guerrero-Viu et al.~\cite{guerreroviu2025finegrained} extend
material selection to finer levels, including textures and
subtextures. MAOAM~\cite{park2026maoam} enables object- and material-aware
selection through point and text prompts.
Alchemist~\cite{sharma2023alchemistparametriccontrolmaterial}
uses diffusion-based image editing to provide parametric
control over material appearance.

In the context of 3D assets, SAMa~\cite{fischer2024sama}
constructs a click-conditioned material-similarity
representation from multi-view observations, enabling
view-consistent material selection and subsequent PBR
material replacement.
These approaches use learned, query-dependent similarity to
establish material correspondences.

Our approach partitions the shared UV atlas into material
groups before user interaction.
We use recovered base colour, metallicity, and roughness
as material descriptors, allowing surface regions with
similar reflectance properties to share a common label
irrespective of their spatial connectivity.
Our method reuses the precomputed labels across queries and
viewpoints. Each new selection requires only a UV group
lookup and mask construction.
This enables efficient, view-consistent material editing
without requiring a separately trained selection model
or query-dependent similarity inference.

\section{Method}
\label{sec:method}

\begin{figure*}[!t]
    \centering
    \includegraphics[width=\textwidth]{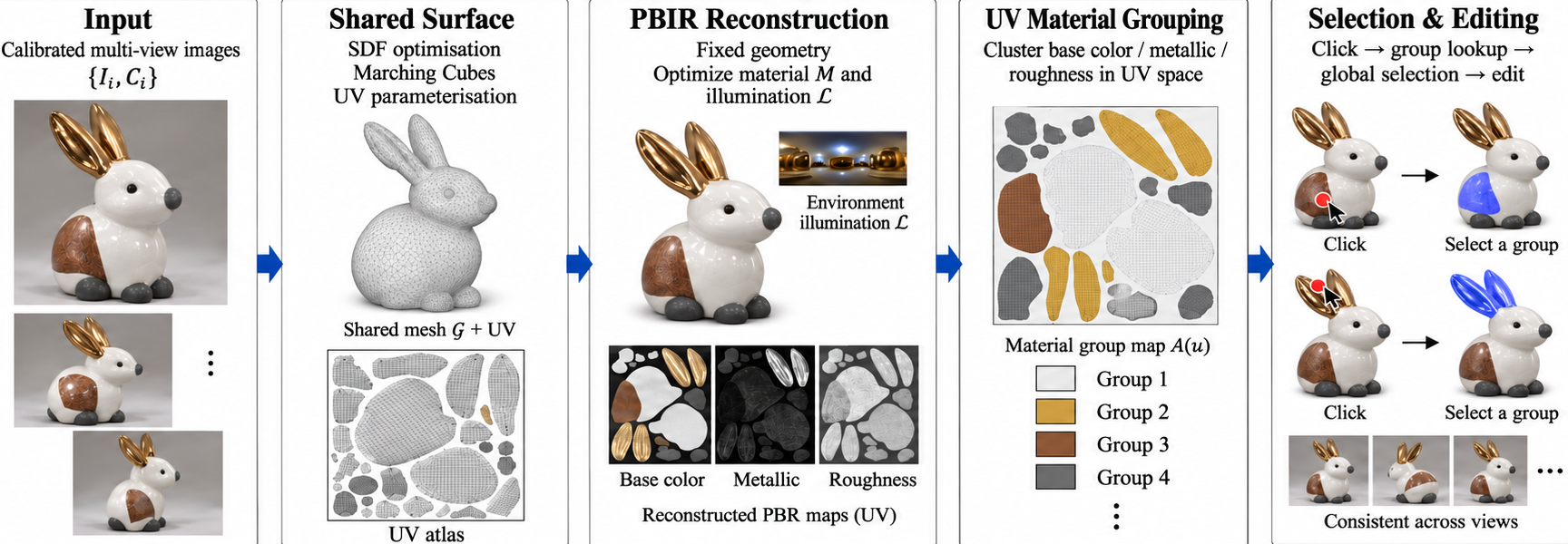}
    \caption{
        Overview of view-consistent 3D material selection
        and editing on a rabbit.
        We first optimise a signed distance field (SDF),
        extract a triangle mesh using Marching Cubes, and
        parameterise its surface in UV space.
        With the geometry fixed, we use differentiable inverse
        rendering to recover spatially varying base colour,
        metallicity, and roughness, along with the environment
        illumination. We cluster the recovered material parameters
        to form reusable material groups in the shared UV atlas.
        A single click selects all surface regions in the
        corresponding group, including disconnected and occluded
        regions, enabling view-consistent material editing.
    }
    \label{fig:method_overview}
\end{figure*}

The inputs are a set of calibrated multi-view images
$\mathcal{I}=\{I_i\}_{i=1}^{N}$ of a static object and the
corresponding cameras $\{\mathbf{C}_i\}_{i=1}^{N}$.
We assume unknown illumination that is approximately constant
across the input views. Our goal is to reconstruct an editable
3D asset that supports efficient, view-consistent material
selection and editing.

As illustrated in \autoref{fig:method_overview},
our framework first reconstructs a UV-parameterised
mesh $\mathcal{G}$.
With geometry fixed, we jointly estimate a spatially
varying material field $\mathcal{M}$ and an environment
map $\mathcal{L}$ through differentiable inverse rendering.
We subsequently cluster the recovered material parameters
to construct a material-group label map $A$ in the
shared UV atlas.

Once the label map is available, we use an image-space click
to look up the corresponding material group and construct a
surface-domain mask that identifies which texels of
$\mathcal{M}$ to edit. The mask defines a consistent
selection across viewpoints without query-dependent inference
or optimisation.

\subsection{3D Surface Reconstruction}
\label{sec:surface_reconstruction}

We adopt the SDF-based reconstruction approach of
DiffReg~\cite{ling2026diffusion} to recover geometry
from calibrated multi-view observations.
We use Marching Cubes to extract the zero level set of the
optimised SDF as a triangle mesh $\mathcal{G}$ and then
parameterise the mesh in UV space.

We hold the mesh fixed throughout material and illumination
optimisation.
Its UV parameterisation establishes a shared surface-domain
representation for subsequent material reconstruction,
grouping, selection, and editing.
Both material attributes and selection masks are tied directly
to locations on the reconstructed surface.

\subsection{Fixed-Geometry Material Reconstruction}
\label{sec:material_representation}

\subsubsection{Material Representation and Similarity Prior}

At each valid UV coordinate $\mathbf{u}$, we represent the
surface material with an editable vector of PBR parameters
\begin{equation}
    \mathcal{M}(\mathbf{u})
    =
    \left[
        \mathbf{c}(\mathbf{u})^{\mathsf{T}},
        m(\mathbf{u}),
        r(\mathbf{u})
    \right]^{\mathsf{T}},
    \label{eq:material_representation}
\end{equation}
where $\mathbf{c}(\mathbf{u})\in[0,1]^3$ denotes
linear-RGB base colour,
$m(\mathbf{u})\in[0,1]$ denotes metallicity, and
$r(\mathbf{u})\in[0.05,1]$ denotes roughness.
We represent distant illumination using an environment map
$\mathcal{L}(\boldsymbol{\omega})$ parameterised by the
incident direction $\boldsymbol{\omega}$.

Following DiffReg~\cite{ling2026diffusion}, we incorporate
a learned material-similarity prior derived from per-view
predictions.
The resulting material affinities encourage inverse rendering
to recover similar material parameters in regions with
similar predicted reflectance properties.

This regularisation and photometric supervision jointly
constrain material recovery. The recovered parameters provide
a physically motivated space for material grouping.

\subsubsection{Material and Illumination Optimisation}
\label{sec:material_illumination_optimization}

With the reconstructed geometry $\mathcal{G}$ fixed,
we jointly optimise the material field $\mathcal{M}$
and environment illumination $\mathcal{L}$.
For each camera $\mathbf{C}_i$, we predict the image as
\begin{equation}
    \hat{I}_i
    =
    \Rend\!\left(
        \mathcal{G},
        \mathcal{M},
        \mathcal{L};
        \mathbf{C}_i
    \right),
    \label{eq:rendering}
\end{equation}
where $\Rend$ denotes a differentiable physically based
renderer.

To recover the material and illumination parameters, we minimise
\begin{equation}
\begin{split}
    \Loss_{\mathrm{PBIR}}
    =
    &\sum_{i=1}^{N}
    \Loss_{\mathrm{photo}}
    \!\left(
        \hat{I}_i,
        I_i;
        \Omega_i
    \right)
    \\
    &+
    \lambda_{\mathrm{sim}}
    \Loss_{\mathrm{sim}},
\end{split}
\label{eq:material_illumination_objective}
\end{equation}
where $\Loss_{\mathrm{photo}}$ denotes the relative
mean-squared photometric error, and $\Omega_i$ contains
the foreground and mesh-coverage weights for view $i$.

The similarity regulariser $\Loss_{\mathrm{sim}}$
penalises discrepancies between the recovered material
parameters of regions identified as similar. The weight
$\lambda_{\mathrm{sim}}$ controls the contribution of this
regulariser.

The optimised material field provides both editable
surface attributes for physically based rendering and
material descriptors for the grouping procedure
described below.

\subsection{UV-Space Material Grouping}
\label{sec:material_grouping}

We use the recovered PBR parameters in the shared UV atlas
to compute reusable material groups before user interaction.
Subsequent selections use these groups and require no
query-dependent similarity inference or graph propagation.
Regions with similar recovered material properties can be
selected together even when they are spatially disconnected.

\subsubsection{Material Descriptor}
\label{sec:material_descriptor}

Let $\mathcal{U}_{\mathrm{valid}}$ denote the set of
texels covered by the reconstructed mesh in the UV atlas.
For each valid texel
$\mathbf{u}\in\mathcal{U}_{\mathrm{valid}}$,
we scale the recovered PBR parameters by per-attribute
similarity tolerances to obtain the descriptor
\begin{equation}
    \mathbf{d}(\mathbf{u})
    =
    \left[
        \frac{\mathbf{c}(\mathbf{u})^{\mathsf{T}}}
             {3\tau_c},
        \frac{m(\mathbf{u})}{\sqrt{3}\tau_m},
        \frac{r(\mathbf{u})}{\sqrt{3}\tau_r}
    \right]^{\mathsf{T}},
    \label{eq:material_descriptor}
\end{equation}
where $\tau_c$, $\tau_m$, and $\tau_r$ are positive
similarity tolerances associated with base colour,
metallicity, and roughness, respectively.

The scaling balances the contributions of the three material
attributes to the Euclidean distance used for clustering.
The attributes contribute equally to the squared distance
when the root-mean-square difference across the RGB channels
equals $\tau_c$ and the absolute differences in metallicity
and roughness equal $\tau_m$ and $\tau_r$, respectively.
Increasing an attribute's tolerance makes cluster assignment
less sensitive to that attribute.

Observed RGB values encode the combined effects of material
properties and illumination. The recovered PBR parameters
represent base colour, metallicity, and roughness explicitly,
allowing the grouping to account for variations in each attribute.

The valid UV domain may include weakly observed surface
regions where the recovered material parameters are less
reliable.

\subsubsection{Adaptive Clustering}
\label{sec:adaptive_clustering}

We initialise material-group centres using a farthest-first
strategy applied to a subset of valid texel descriptors.
We choose the sampled descriptor closest to the sample mean
as the first centre. At each subsequent step, we choose the
sampled descriptor farthest from its nearest existing centre.

In automatic mode, centre initialisation terminates when
every sampled descriptor lies within unit Euclidean
distance of an existing centre or the maximum cluster
count $K_{\max}$ is reached.
Alternatively, the user may specify a fixed number
of clusters $K$.

We refine the initial centres using at most 20 Lloyd
iterations of $K$-means clustering.
Each iteration assigns sampled descriptors to their nearest
centres and replaces each centre with the mean of its
assigned descriptors. We remove empty or duplicate clusters,
which may reduce the final number of material groups.

\subsubsection{Full-Atlas Assignment}
\label{sec:full_atlas_coverage}

Uniform subsampling may overlook small surface regions
with distinct material properties.
In automatic mode, we also examine the descriptors of all
valid texels in the UV atlas to improve coverage.

If the farthest valid texel descriptor is more than one
unit from its nearest cluster centre and the cluster budget
permits, we add that descriptor as a representative.

Given the resulting representatives
$\{\boldsymbol{\mu}_k\}_{k=1}^{K}$, the assignment of each
valid texel to its nearest representative is
\begin{equation}
    A(\mathbf{u})
    =
    \underset{k\in\{1,\ldots,K\}}{\arg\min}
    \left\lVert
        \mathbf{d}(\mathbf{u})
        -
        \boldsymbol{\mu}_k
    \right\rVert_2^2,
    \label{eq:material_group_map}
\end{equation}
where $A(\mathbf{u})\in\{1,\ldots,K\}$ denotes
the material-group label associated with texel
$\mathbf{u}$.
Texels outside $\mathcal{U}_{\mathrm{valid}}$
remain unassigned.

Group assignment depends only on material descriptors, so a
material group can span multiple UV charts and disconnected
mesh components.
The resulting label map therefore provides a reusable
surface-domain representation for material selection
across viewpoints.

\subsection{Interactive Selection and Editing}
\label{sec:interactive_selection}

\subsubsection{Click-to-Group Selection}
\label{sec:material_selection}

Once the material-group label map has been constructed,
interactive selection requires no further clustering,
similarity inference, or graph optimisation.

Let $\mathbf{x}^{*}$ denote a clicked foreground pixel
in a calibrated interaction view with camera $\mathbf{C}$.
We use rendered correspondence buffers to identify the
visible triangle and the point where the camera ray
intersects it. We then use barycentric interpolation to obtain
the corresponding UV coordinate
\begin{equation}
    \mathbf{u}^{*}
    =
    \Phi_{\mathrm{UV}}
    \!\left(
        \mathbf{x}^{*};
        \mathcal{G},
        \mathbf{C}
    \right),
    \label{eq:click_to_uv}
\end{equation}
where $\Phi_{\mathrm{UV}}$ denotes the mapping from
an image-space pixel to its corresponding surface
location in the UV atlas.

For a valid surface intersection, a nearest-texel lookup
returns the selected material-group label
\begin{equation}
    k^{*}=A(\mathbf{u}^{*}).
    \label{eq:selected_material_group}
\end{equation}

We define the binary UV mask as
\begin{equation}
    S(\mathbf{u})
    =
    \ind\!\left[
        A(\mathbf{u})=k^{*}
    \right],
    \qquad
    \mathbf{u}\in\mathcal{U}_{\mathrm{valid}},
    \label{eq:material_group_selection}
\end{equation}
where $\ind[\cdot]$ denotes the indicator function.
The mask covers every valid texel in the selected group.

Clicks that resolve to the same material-group label
retrieve the same UV mask from any viewpoint. The mask
covers all surface regions with the selected label,
including regions that are spatially disconnected or
occluded in the prompt view.

Although a single click is generally sufficient to
retrieve the intended material region, spatial variations
in the recovered reflectance parameters may cause a
target material to span multiple groups.
In such cases, additional clicks can refine the selection
by combining the corresponding group masks, without
requiring query-dependent optimisation.

The selection remains fixed in the shared UV domain,
while its image-space projection varies according to
the camera viewpoint and surface visibility.
This formulation enables persistent, view-consistent
material selection with minimal user interaction.

\subsubsection{Material Editing and Relighting}
\label{sec:material_editing}

Given the binary selection mask $S$, we assign the requested
target values to the selected material channels in the
shared UV atlas.

For a material channel
$q\in\{\mathbf{c},m,r\}$,
the edited parameter field is defined as
\begin{equation}
    q'(\mathbf{u})
    =
    \begin{cases}
        q_{\mathrm{target}},
        & S(\mathbf{u})=1,\\
        q(\mathbf{u}),
        & S(\mathbf{u})=0,
    \end{cases}
    \label{eq:material_editing}
\end{equation}
where $q_{\mathrm{target}}$ denotes the user-specified
value for the edited channel.
The edit applies only to the material channels selected
for modification.

We implement material editing using
Mitsuba~3~\cite{Mitsuba3}.
Geometry, camera parameters, and illumination remain
fixed during material editing, and the parameter
assignment requires no further inverse-rendering
optimisation.

The edits apply directly to the surface texels, so they
remain consistent across viewpoints, including regions
occluded in the prompt view. We can also relight the edited
asset by replacing its environment map.


\section{Experiments}
\label{sec:experiments}

We evaluate geometric reconstruction on the synthetic red--blue
block and demonstrate view-consistent material selection, editing,
and relighting on both the block and the photographed gnome.
We also examine how seed size affects graph-based selection and
how recovered material parameters contribute to material grouping.
\autoref{sec:qualitative_comparison} presents quantitative
comparisons with SAMa and seed-guided graph propagation across
three scenes.

\subsection{Evaluation Setup}
\label{sec:datasets}

We evaluate our framework on the red--blue block from
DTC-Synthetic~\cite{ling2026diffusion}, the gnome from
Stanford-ORB~\cite{kuang2023stanfordorb}, and Hot Dog from
Synthetic4Relight~\cite{zhang2022invrender}.
The red--blue block has reference geometry and distinct materials
distributed across disconnected surface components, allowing us to
evaluate reconstruction and material selection under controlled
conditions. The photographed gnome poses a more challenging
selection task across spatially separated regions, including the
painted face and hands.

We conduct all reconstruction and rendering experiments on
an NVIDIA RTX~6000 GPU and use Mitsuba~3 for differentiable
physically based rendering.
We represent material selection masks in a shared UV atlas
at a resolution of $1024 \times 1024$.

\subsection{Geometry Reconstruction}
\label{sec:metrics}

We compare the SDF-based reconstruction adopted from
DiffReg~\cite{ling2026diffusion} with 3D-Materialist on the
red--blue block. 3D-Materialist is a multi-view extension of
Materialist~\cite{wang2026materialist} that integrates geometric
information through surface lifting, fusion, and graph-based
filtering without SDF optimisation.

We measure reconstruction accuracy by computing the mean
nearest-neighbour distance from the reconstructed surface to the
reference surface as
\begin{equation}
    \mathrm{Accuracy}(R,G)
    =
    \frac{1}{|R|}
    \sum_{r \in R}
    \min_{g \in G}
    \|r-g\|_2,
    \label{eq:reconstruction_accuracy}
\end{equation}
where $R$ and $G$ denote point sets sampled from the reconstructed
and reference surfaces, respectively.
This directional metric measures geometric proximity to the
reference surface, with lower values indicating smaller
reconstruction errors.

\begin{figure}[!t]
    \centering
    \setlength{\tabcolsep}{0.035cm}
    \begin{tabular}{@{}ccc@{}}
        \textbf{Ground Truth} &
        \textbf{3D-Materialist} &
        \shortstack{\textbf{SDF-based}\\\textbf{Reconstruction}} \\
        \includegraphics[
            width=0.32\linewidth,
            height=1.12in,
            keepaspectratio
        ]{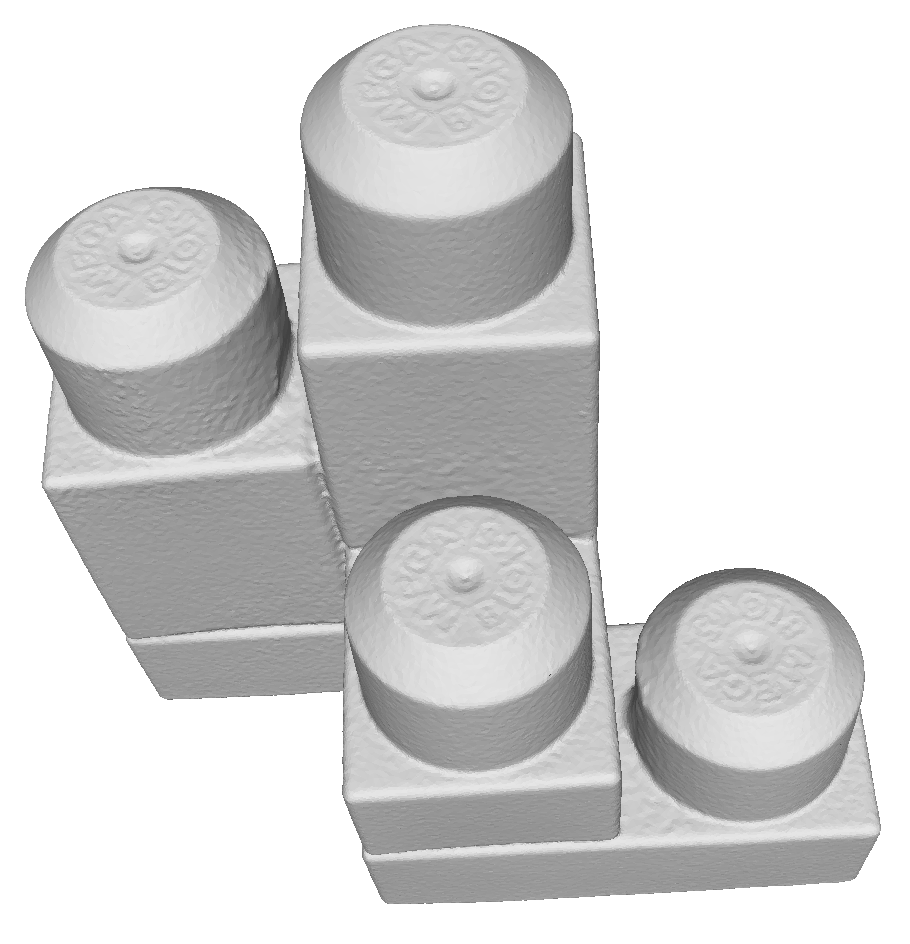}
        &
        \includegraphics[
            width=0.32\linewidth,
            height=1.12in,
            keepaspectratio
        ]{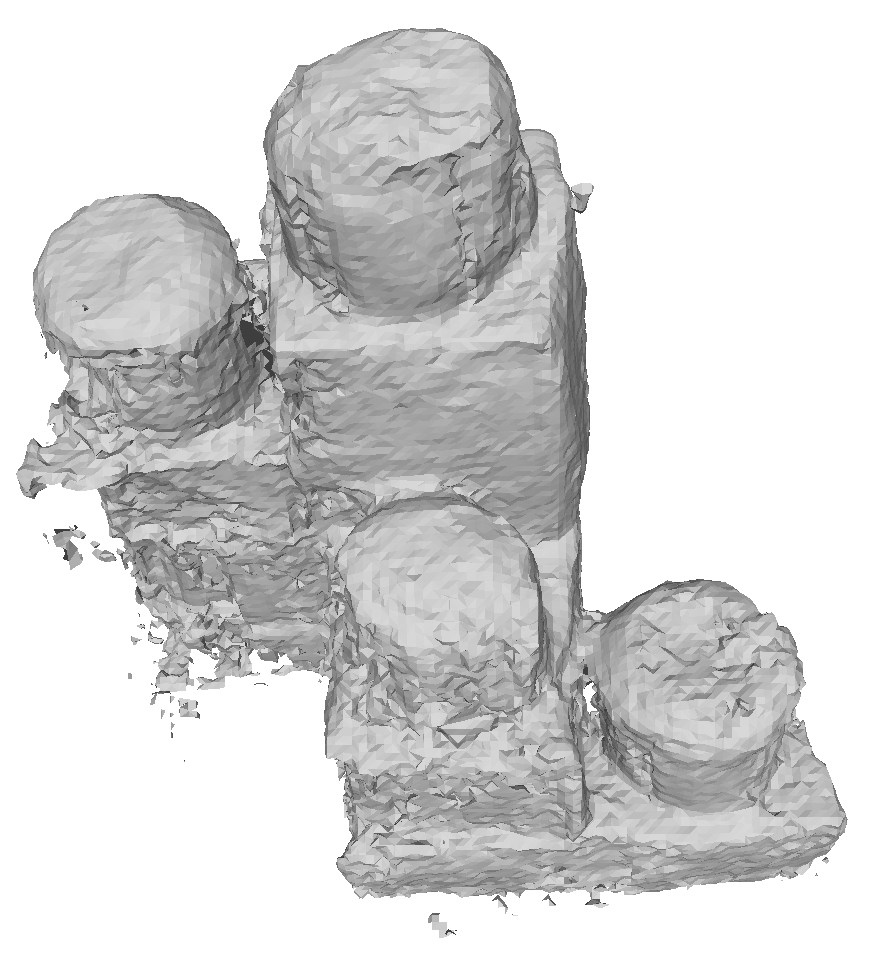}
        &
        \includegraphics[
            width=0.32\linewidth,
            height=1.12in,
            keepaspectratio
        ]{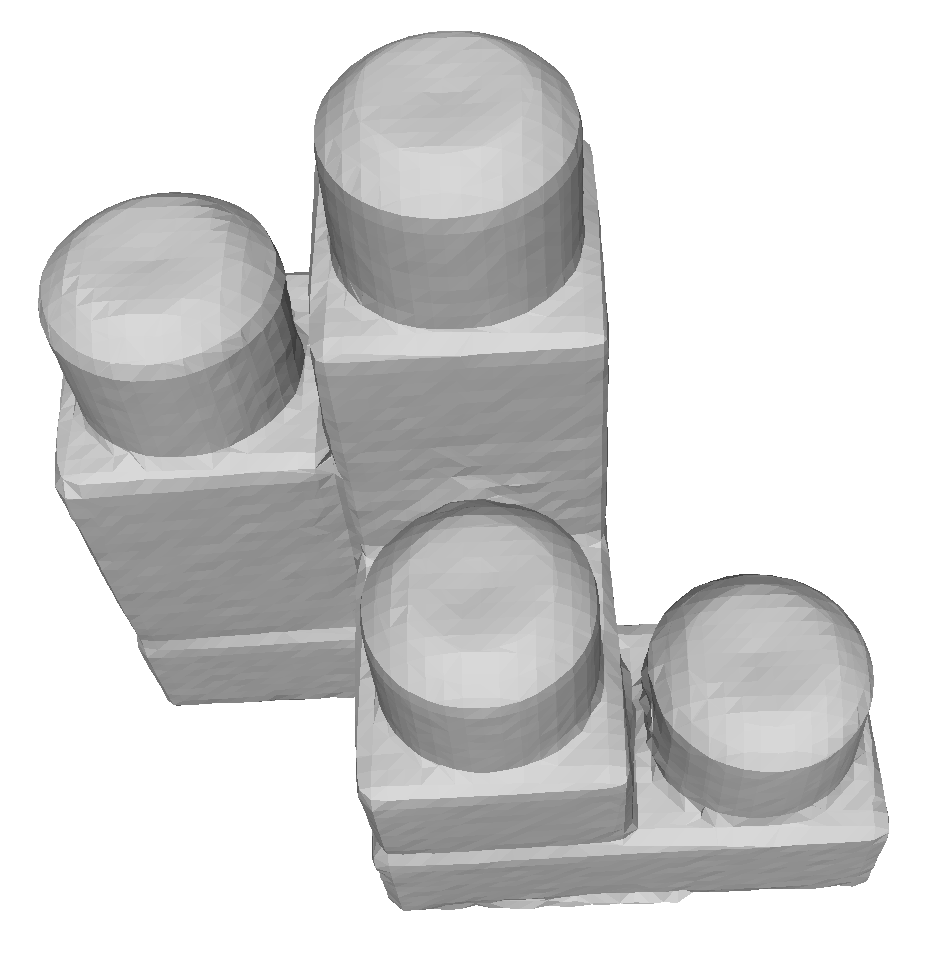}
        \\
        Mean distance $\downarrow$ &
        $0.011788$ & $\mathbf{0.004556}$ \\
    \end{tabular}
    \caption{
        Geometric reconstruction of the red--blue block.
        The panels show the reference geometry, 3D-Materialist,
        and SDF-based reconstruction from left to right.
        The reported values are mean nearest-neighbour distances
        from the reconstructed surface to the reference surface
        (Eq.~\eqref{eq:reconstruction_accuracy}).
    }
    \label{fig:3d_reconstruction}
\end{figure}

As shown in \autoref{fig:3d_reconstruction}, the SDF-based
reconstruction achieves a mean nearest-neighbour distance
of $0.004556$, compared with $0.011788$ for 3D-Materialist,
representing a reduction of approximately $61.4\%$ in
the measured geometric error.
These results motivate the use of SDF-based reconstruction
as the geometric foundation for subsequent material recovery
and surface-domain editing.

\subsection{Selection and Editing Across Views}
\label{sec:selection_protocol}

\begin{figure}[!t]
    \centering
    \includegraphics[
        width=\linewidth,
        height=1.9in,
        keepaspectratio
    ]{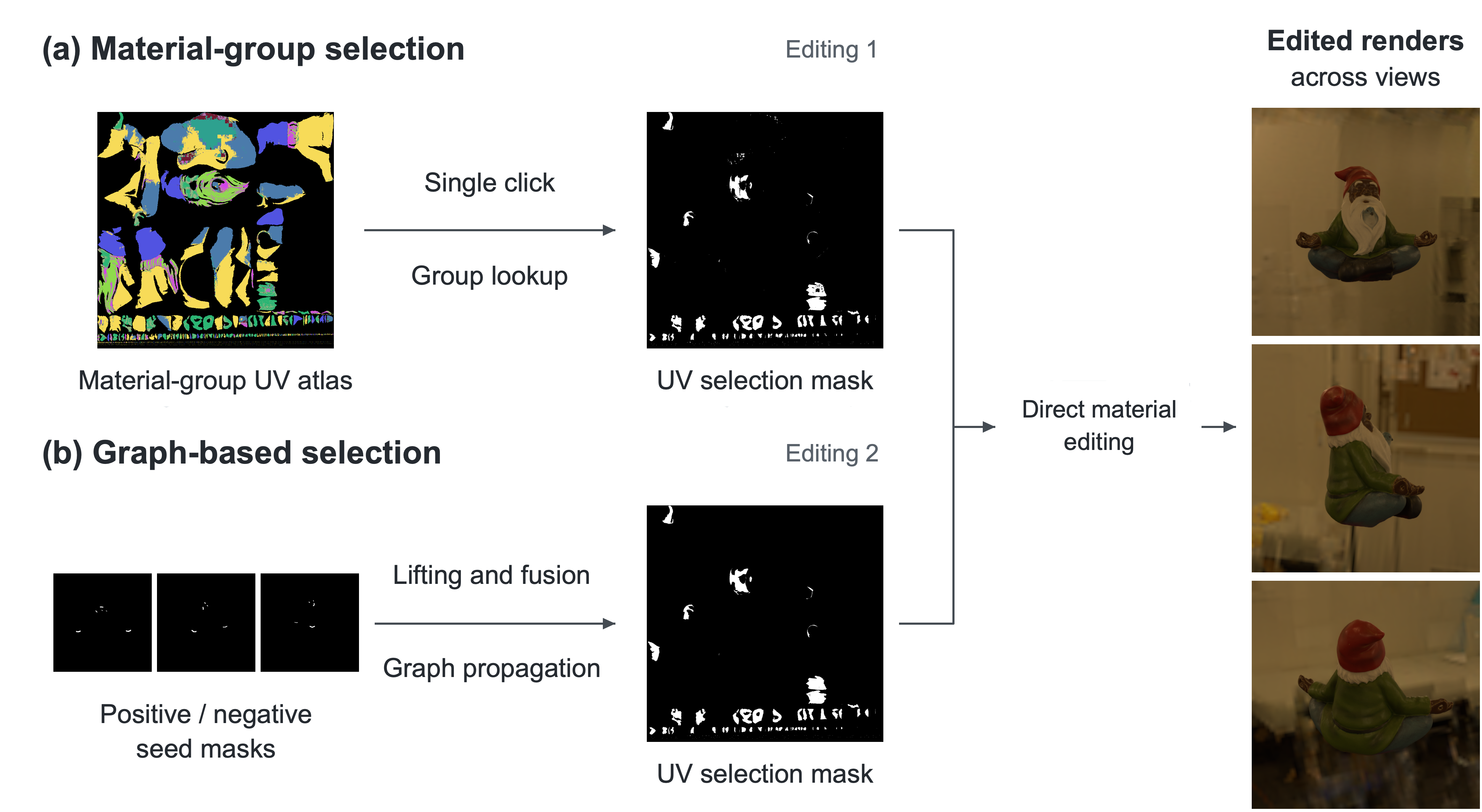}
    \caption{
        Comparison of two material selection and editing workflows.
        Editing~1 maps a single image-space click to the UV atlas
        and retrieves the corresponding precomputed material group.
        Editing~2 lifts image-space seeds onto the reconstructed
        surface and propagates their influence through a graph.
        Both workflows apply material edits to the texels
        specified by their resulting UV masks.
    }
    \label{fig:selection}
\end{figure}

We examine two material selection strategies on the same
reconstructed asset (\autoref{fig:selection}). Each strategy
generates a surface selection mask, then applies the direct
editing procedure described in \autoref{sec:material_editing}.

To evaluate cross-view selection accuracy, we project each
binary UV mask into the held-out views via ray casting.
For each interaction, we aggregate true-positive
($\mathrm{TP}_v$), false-positive ($\mathrm{FP}_v$),
and false-negative ($\mathrm{FN}_v$) pixel counts across
evaluation views. We compute the intersection over union (IoU)
from these totals as
\begin{equation}
    \mathrm{IoU} =
    \frac{\sum_v \mathrm{TP}_v}
    {\sum_v(\mathrm{TP}_v+\mathrm{FP}_v+\mathrm{FN}_v)}.
    \label{eq:selection_iou}
\end{equation}
We report the mean IoU across 16 interaction trials per scene.

\noindent\textbf{Material-group lookup (Editing~1).}
A click retrieves the precomputed material-group label of
the corresponding UV texel and selects all texels sharing
that label, including spatially disconnected regions and
regions occluded in the prompt view.
Additional clicks can refine the selection when the intended
material spans multiple groups.

\noindent\textbf{Seed-guided graph propagation (Editing~2).}
Positive and negative image-space seeds specify regions to
include and exclude, respectively.
We lift the seeds onto the reconstructed surface, propagate
their influence through the surface graph, and transfer the
resulting selection to the UV atlas for editing.

Both strategies produce persistent surface-domain masks,
allowing material edits to remain consistent across viewpoints.

\subsubsection{Effect of Seed Size}
\label{sec:selection}

For Graph Seed, we construct material descriptors from the
shared texture atlas and assign uniform uncertainty to mesh
vertices.
In the main comparison, we centre a positive brush on the
clicked pixel and use a radius of $15$ pixels at a resolution
of $512 \times 512$. We lift the visible surface samples within
the brush onto the mesh and propagate their influence through
the surface graph to generate a UV selection mask.

To assess sensitivity to seed size, we repeat the 16 trials
per scene using only the clicked pixel and retain the
brush-tuned graph, solver parameters, and mask threshold.
As shown in \autoref{tab:point_seed_ablation}, restricting
the seed to a single pixel reduces the mean IoU to below
$0.03\%$ across all three scenes.
The decrease shows that the evaluated graph propagation
configuration is sensitive to seed size.

Our approach uses the UV label of a single clicked pixel
to select the entire precomputed group, achieving mean IoU
values between $95.78\%$ and $99.29\%$ without a brush.
These results illustrate the advantage of precomputed
material grouping under minimal user input.

\begin{table}[!ht]
    \centering
    \caption{Effect of seed size on mean held-out IoU (\%) across 16 trials per scene. Graph Seed uses the same brush-tuned settings in both conditions. Our method uses a single pixel for material-group lookup.}
    \label{tab:point_seed_ablation}
    \footnotesize
    \setlength{\tabcolsep}{4pt}
    \renewcommand{\arraystretch}{1.12}
    \begin{tabular}{@{}lrrr@{}}
        \toprule
        & \multicolumn{2}{c}{Graph Seed $\uparrow$} & \\
        \cmidrule(lr){2-3}
        Scene & Single pixel & 15 px radius & Ours $\uparrow$\\
        \midrule
        Red--blue block & 0.002 & 99.28 \% & \textbf{99.29 \%} \\
        Gnome           & 0.021 & \textbf{97.79 \%} & 97.03 \% \\
        Hot Dog         & 0.0001 & \textbf{97.48 \%} & 95.78 \%\\
        \bottomrule
    \end{tabular}
\end{table}

\subsection{Material Descriptor Ablation}
\label{sec:ablation}

We investigate the contribution of recovered physically based
material parameters to material grouping on the Stanford-ORB
gnome, targeting the hat and skin materials.
All variants share the reconstructed mesh, UV atlas,
16 interaction prompts, and 10 held-out views used in
\autoref{sec:qualitative_comparison}.

We compare fused RGB, recovered base colour, and the full
recovered PBR descriptor. For fused RGB, we average the visible
linear RGB observations from 61 training images at each texel.
We recover base colour through inverse rendering. The full PBR
descriptor also includes recovered metallicity and roughness.

We first apply the same adaptive clustering settings to
all descriptors.
To control for differences in grouping granularity,
we repeat the experiment with a fixed number of groups
($K=16$).

We evaluate both the full set of held-out views and an
occlusion subset. For each interaction, we cast a ray from
each held-out camera towards the clicked surface point.
We retain views in which the mesh occludes that point and
the reference target material remains visible.

\begin{table}[t]
    \centering
    \caption{
        Ablation of material grouping descriptors on the gnome.
        We report mean IoU (\%) across 16 interactions on held-out views.
        The occlusion subset comprises 88 click--view pairs
        in which the clicked surface point is occluded while
        the target material remains visible.
        Within each clustering configuration, \textbf{bold}
        marks the best result and \underline{underlining}
        marks the second-best result.
    }
    \label{tab:gnome_descriptor_ablation}
    \small
    \setlength{\tabcolsep}{3pt}
    \begin{tabular}{@{}lrrr@{}}
        \toprule
        Grouping descriptor &
        Groups &
        \shortstack{All views\\$\uparrow$} &
        \shortstack{Occluded\\$\uparrow$} \\
        \midrule
        \multicolumn{4}{@{}l}{
            \emph{Adaptive clustering}
        } \\
        Fused RGB
            & 2 & 10.95 & 11.30 \\
        Recovered base colour
            & 6 & \underline{59.27} & \underline{59.59} \\
        Full recovered PBR
            & 16 & \textbf{97.03} & \textbf{97.21} \\
        \midrule
        \multicolumn{4}{@{}l}{
            \emph{Fixed group count ($K=16$)}
        } \\
        Fused RGB
            & 16 & 35.99 & 34.65 \\
        Recovered base colour
            & 16 & \underline{52.91} & \underline{54.19} \\
        Full recovered PBR
            & 16 & \textbf{95.54} & \textbf{96.47} \\
        \bottomrule
    \end{tabular}
\end{table}

\subsubsection{Ablation Results}
As reported in \autoref{tab:gnome_descriptor_ablation},
the full recovered PBR descriptor consistently outperforms
both fused RGB and recovered base colour under adaptive
and fixed-count clustering.

Under adaptive clustering, the full PBR descriptor achieves
a mean IoU of $97.03\%$, reproducing the result reported
in \autoref{tab:synthetic4relight}.
Differences in group counts may explain part of the
performance gap under adaptive clustering. The advantage
persists at a fixed group count.

At $K=16$, incorporating metallicity and roughness improves
mean IoU over recovered base colour by $42.63$ percentage
points across all held-out views and by $42.28$ percentage
points on the occlusion subset.
The gain at a fixed group count indicates that the recovered
metallicity and roughness contribute to selection accuracy.

The high IoU on the occlusion subset shows that combining
recovered reflectance parameters with a shared surface
representation supports accurate selection even when the
clicked surface point is occluded.

\section{Comparisons}
\label{sec:qualitative_comparison}

We compare material-group lookup with SAMa and seed-guided graph
propagation on the red--blue block, the gnome, and Hot Dog. Within each
scene, all methods use the same reconstructed mesh and UV atlas, with
identical prompt cameras and click locations for each trial. SAMa uses
base-colour and depth renders of the shared asset. Graph propagation and
material-group lookup use the corresponding base-colour, metallicity, and
roughness maps.

\noindent\textbf{Hot Dog asset preparation.}
For Hot Dog from Synthetic4Relight~\cite{zhang2022invrender}, we
reconstruct the mesh from RGB images and build the UV material atlas
by projecting the reference albedo and roughness maps from 67
calibrated source views. We fuse visible samples using weights based
on viewing angle and distance, and fill unobserved texels using their
nearest observed neighbours in 3D. We set metallicity to zero. The 66
held-out evaluation views are disjoint from the atlas construction
views. This setup uses reference-derived material parameters on a
shared reconstructed surface to isolate cross-view material selection
from end-to-end material recovery.

\noindent\textbf{SAMa.}
SAMa~\cite{fischer2024sama} learns material similarity by fine-tuning
SAM~2 on material-annotated videos and uses depth to lift per-view
similarity predictions into 3D. We use the released checkpoint with
a similarity threshold of $0.33$ and exclude the validation and
held-out evaluation views from its conditioning set.

\noindent\textbf{Seed-guided graph propagation.}
Graph Seed centres a positive brush at the shared click location
and uses a radius of $15$ pixels at a resolution of $512 \times 512$.
We lift the seeds onto the reconstructed surface and propagate their
influence through the surface graph, as described in
\autoref{sec:selection}.

\noindent\textbf{Material clustering (Ours).}
We partition the shared UV atlas into material groups once per asset
and reuse the labels across interactions and viewpoints. A single click
selects the entire corresponding group, including regions occluded in
the prompt view. We determine the graph propagation and material
grouping parameters using $14$, $14$, and $34$ validation views for the
red--blue block, the gnome, and Hot Dog, respectively. The selected
clustering configurations produce $4$, $16$, and $25$ material groups,
respectively.

\subsection{Quantitative Results}

For each scene, we conduct 16 selection trials across four prompt
views and two target materials. Each material in each view has two
trial locations, one in the interior and one near a boundary. We
evaluate selection accuracy on $14$, $10$, and $66$ held-out views
for the red--blue block, the gnome, and Hot Dog, respectively.

We derive the reference masks from the original synthetic renders
for the block's red and blue materials, the original textured mesh
for the gnome's hat and skin, and the held-out albedo and roughness
maps for the Hot Dog bun and ketchup. We exclude pixels with
ambiguous reference labels from the evaluation.

For each trial, we aggregate pixel counts across all held-out views
before computing IoU (Eq.~\eqref{eq:selection_iou}). We report the
mean and sample variance across the 16 trials for both IoU and
online selection latency.

We measure online selection latency from a click in a prepared
prompt view to the generation of a binary UV mask. The measured
interval includes query-dependent similarity inference for SAMa,
seed lifting and graph propagation for Graph Seed, and material-group
lookup and mask construction for our method. We exclude prompt
rendering, reusable preprocessing, evaluation, and result export.

\begin{table}[!t]
    \centering
    \caption{Material selection accuracy and online selection latency
        across three scenes, with 16 trials per scene. We compute the
        sample variances using IoU on the $[0,1]$ scale and latency
        in seconds. For each scene and metric, \textbf{bold} marks the
        best mean and \underline{underlining} marks the second-best.
    }
    \label{tab:synthetic4relight}
    \footnotesize
    \setlength{\tabcolsep}{1.5pt}
    \renewcommand{\arraystretch}{1.12}
    \resizebox{\columnwidth}{!}{
    \begin{tabular}{@{}llrrrr@{}}
        \toprule
        Scene & Method &
        \shortstack{Mean IoU\\(\%) $\uparrow$} &
        \shortstack{IoU\\variance} &
        \shortstack{Mean latency\\(s) $\downarrow$} &
        \shortstack{Latency variance\\($\mathrm{s}^2$)} \\
        \midrule

        \multirow{3}{*}{\shortstack[l]{Red--blue\\block}}
        & SAMa
        & \textbf{99.33}
        & $3.83\times10^{-7}$
        & 1.531
        & $2.73\times10^{-5}$ \\

        & Graph Seed
        & 99.28
        & $8.78\times10^{-8}$
        & \underline{1.379}
        & $1.10\times10^{-6}$ \\

        & Ours
        & \underline{99.29}
        & $2.31\times10^{-7}$
        & \textbf{0.001715}
        & $2.33\times10^{-8}$ \\

        \midrule

        \multirow{3}{*}{Gnome}
        & SAMa
        & 93.28
        & $1.04\times10^{-2}$
        & 0.9825
        & $2.49\times10^{-4}$ \\

        & Graph Seed
        & \textbf{97.79}
        & $1.45\times10^{-4}$
        & \underline{0.3304}
        & $8.01\times10^{-5}$ \\

        & Ours
        & \underline{97.03}
        & $1.44\times10^{-4}$
        & \textbf{0.001559}
        & $2.04\times10^{-8}$ \\

        \midrule

        \multirow{3}{*}{Hot Dog}
        & SAMa
        & 73.81
        & $8.78\times10^{-2}$
        & 2.049
        & $3.63\times10^{-4}$ \\

        & Graph Seed
        & \textbf{97.48}
        & $1.57\times10^{-4}$
        & \underline{1.217}
        & $9.48\times10^{-7}$ \\

        & Ours
        & \underline{95.78}
        & $1.20\times10^{-6}$
        & \textbf{0.001584}
        & $9.35\times10^{-9}$ \\

        \bottomrule
    \end{tabular}
    }
\end{table}

\noindent\textbf{Selection accuracy.}
As shown in \autoref{tab:synthetic4relight}, our method achieves
competitive cross-view selection accuracy across all three scenes,
with mean IoU values ranging from $95.78\%$ to $99.29\%$. On the
red--blue block, all three methods achieve comparable accuracy.
Our method is $0.04$ percentage points below SAMa. Graph Seed,
which uses a brush around the clicked pixel, achieves the highest
mean IoU on the gnome and Hot Dog, exceeding our method by $0.76$
and $1.70$ percentage points, respectively.

A single click is generally sufficient to select the intended
material. Spatial variation in the recovered reflectance parameters
can spread a material across several groups. In such cases,
additional clicks can add groups to the selection without
query-dependent optimisation. We use a single click per trial for
all reported results for our method.

\noindent\textbf{Interaction cost.}
For each selection, we map the click to a UV texel, retrieve
its group label, and construct the corresponding binary mask.
After clustering, mean online selection latency ranges from
$1.56$ to $1.72$\,ms across the three scenes. This corresponds
to speedups of $212$--$804\times$ over Graph Seed and
$630$--$1{,}294\times$ over SAMa.

Our approach reuses precomputed material groups across queries.
SAMa constructs a query-specific similarity point cloud and reuses
it across viewpoints~\cite{fischer2024sama}. The reported speedups
refer to initiating a new selection. Displaying an existing
selection from a new viewpoint is a separate operation.

These timings exclude asset reconstruction and reusable
preprocessing, including initial material grouping. Determining
the break-even point would require measuring the differences in
preparation costs and comparing them with the computational
savings per subsequent selection. The low online latency shows the
benefit of amortising material grouping across repeated interactions
on the same asset.

Across the three scenes, precomputed grouping combines competitive
cross-view accuracy with low online latency and allows users to
refine selections with additional clicks when needed.

\begin{figure*}[!t]
    \centering
    \includegraphics[width=0.97\textwidth]{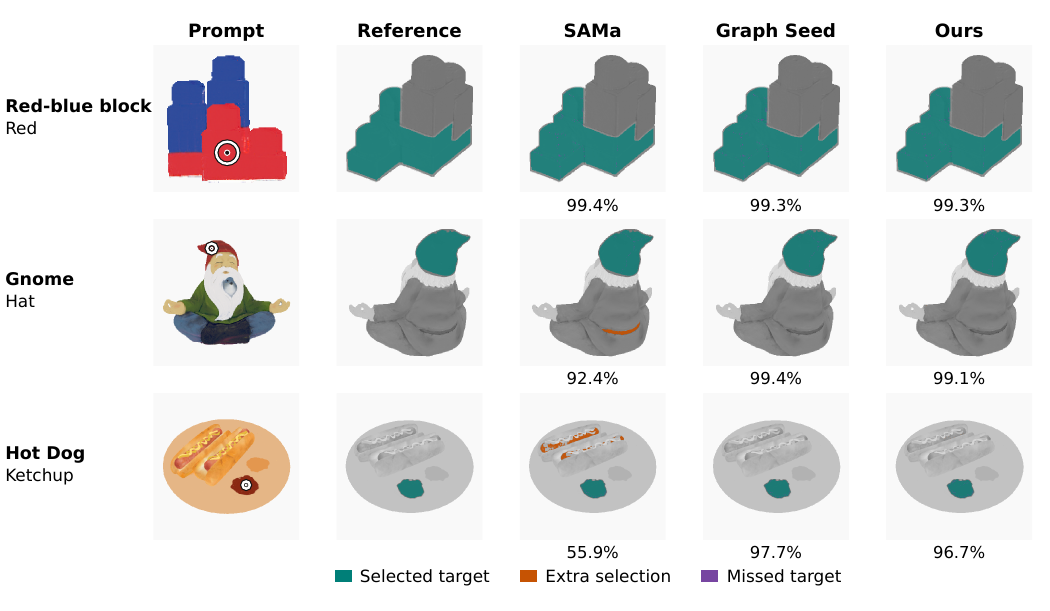}
    \caption{Material selection on held-out views using a
        single-click prompt. The circle in each prompt view marks the
        first interior click for the indicated material. The other
        panels show the held-out view in which the reference mask
        covers the most pixels. In the reference panel, teal marks the
        target material. In the method panels, teal marks true
        positives, orange marks false positives, and purple marks
        false negatives. The percentages report IoU for the view shown.}
    \label{fig:matched_selection}
\end{figure*}

\noindent\textbf{Qualitative observations.}
All three methods produce similar selections for the block's red
material in \autoref{fig:matched_selection}. In the examples shown
for the gnome and Hot Dog, SAMa includes part of the garment in the
hat selection and parts of the sausages in the ketchup selection.
Material-group lookup reduces these false positives in both examples,
yielding more accurate selections for subsequent editing.

\subsection{Material Editing and Relighting}
\begin{figure*}[!t]
    \centering
    \setlength{\tabcolsep}{0.035cm}
    \begin{tabular}{@{}cccccc@{}}
        Reference render &  Reconstruction & Editing 1 & Editing 2 & Relighting A & Relighting B \\
    \includegraphics[height=0.81in]{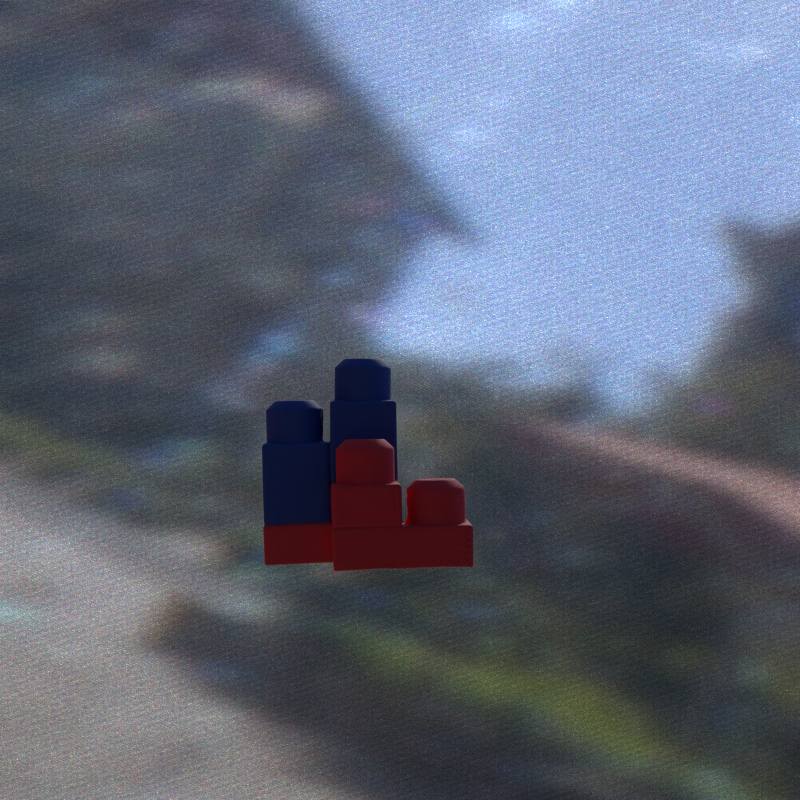}   
    &\includegraphics[height=0.81in]{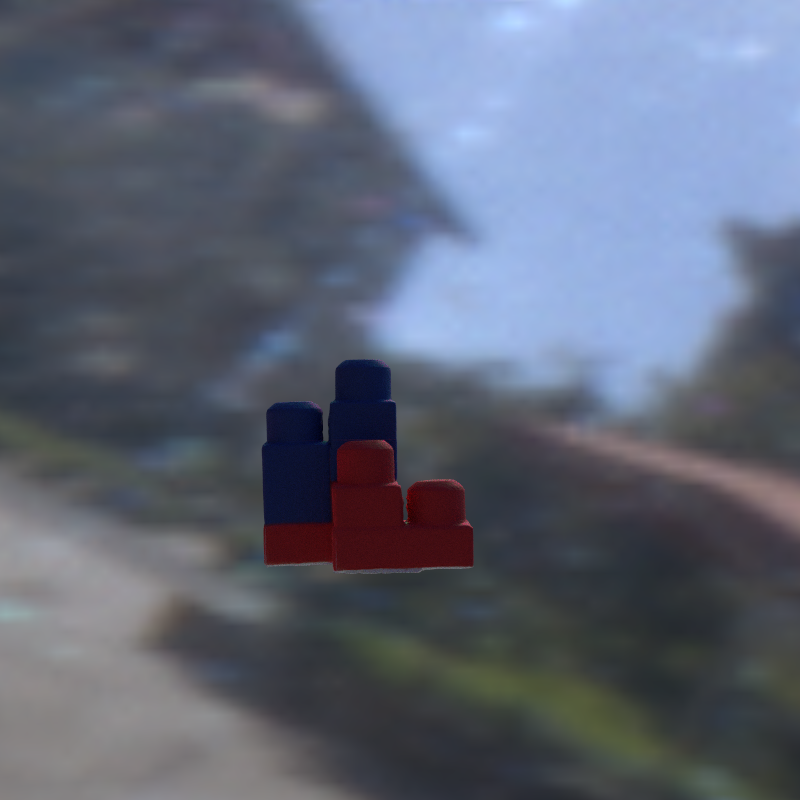}& \includegraphics[height=0.81in]{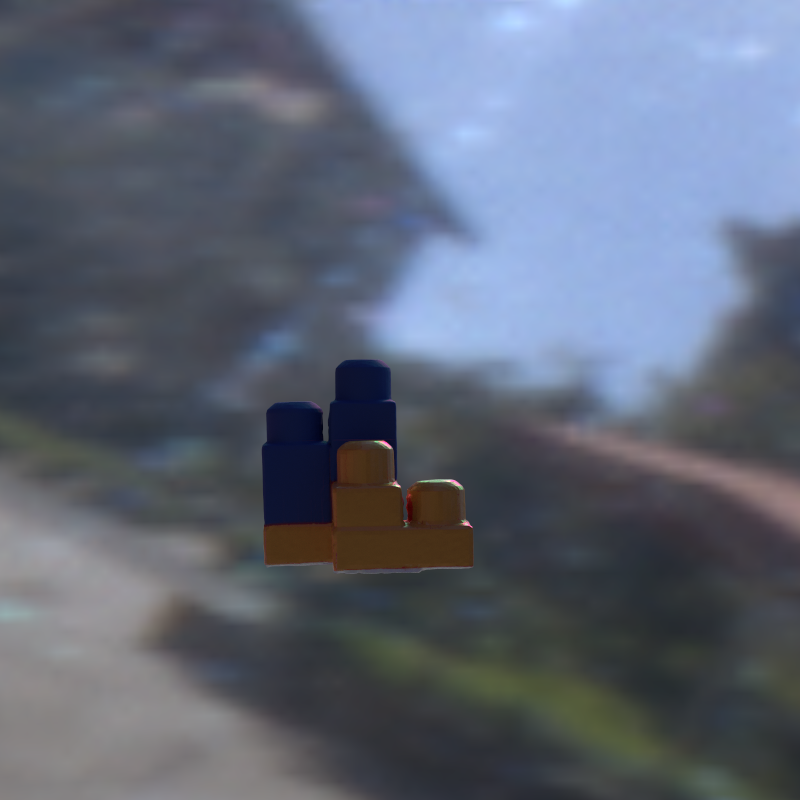} &\includegraphics[height=0.81in]{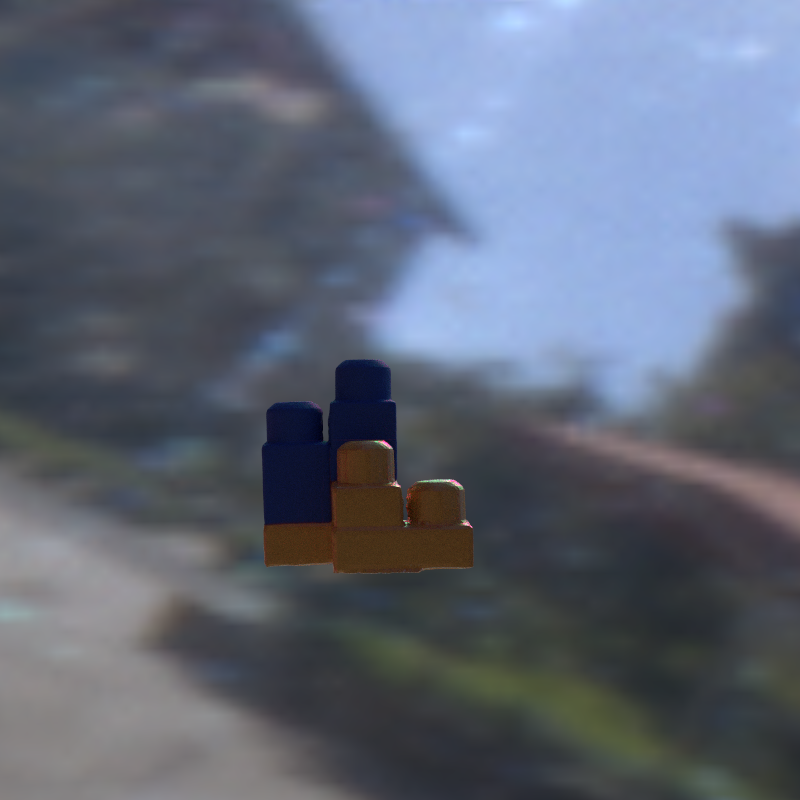} &\includegraphics[height=0.81in]{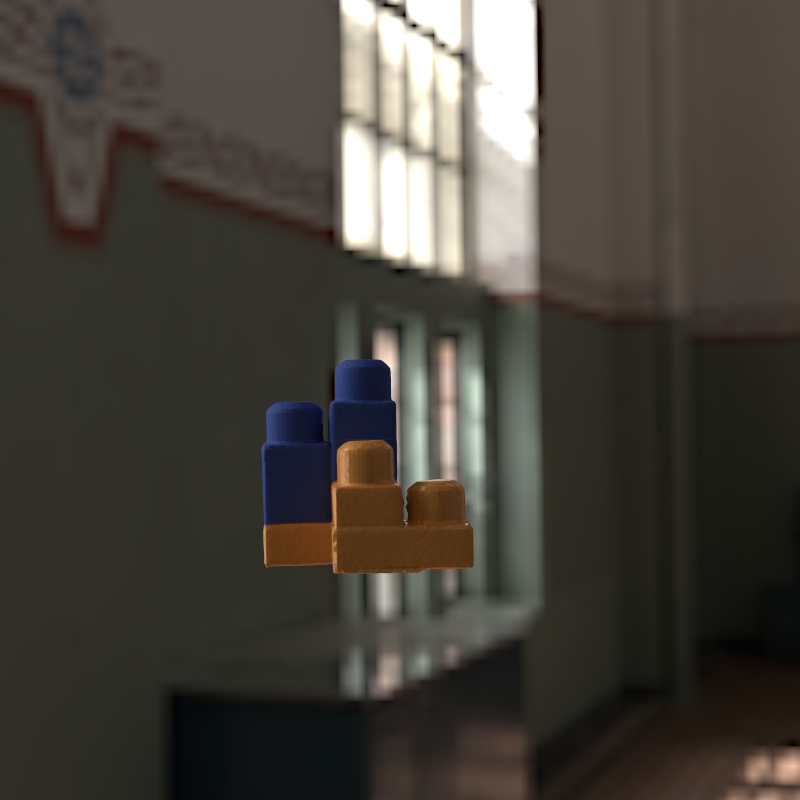}&\includegraphics[height=0.81in]{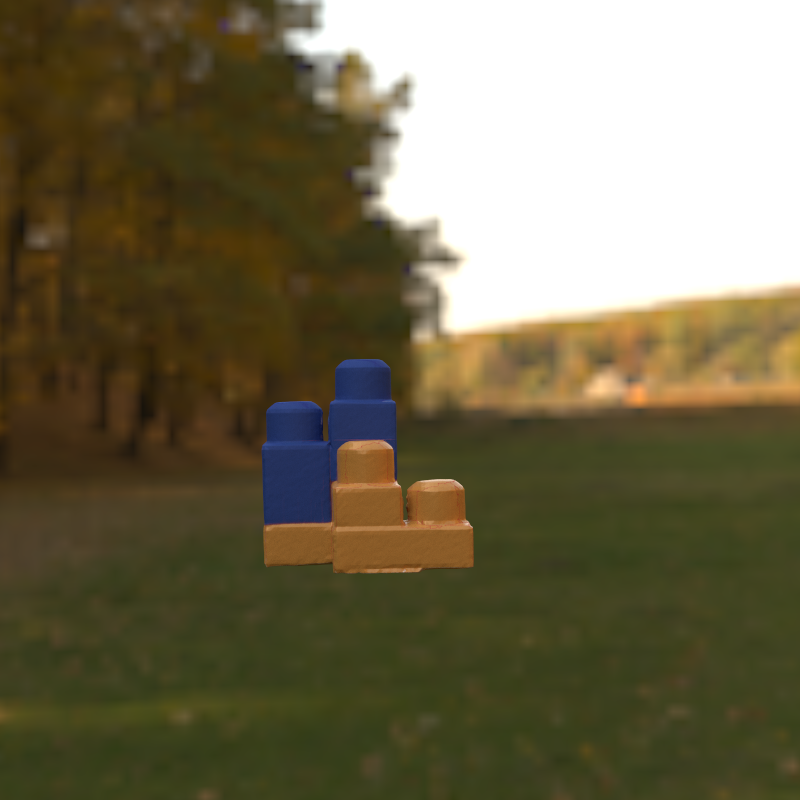}
      
        \\    \includegraphics[height=0.81in]{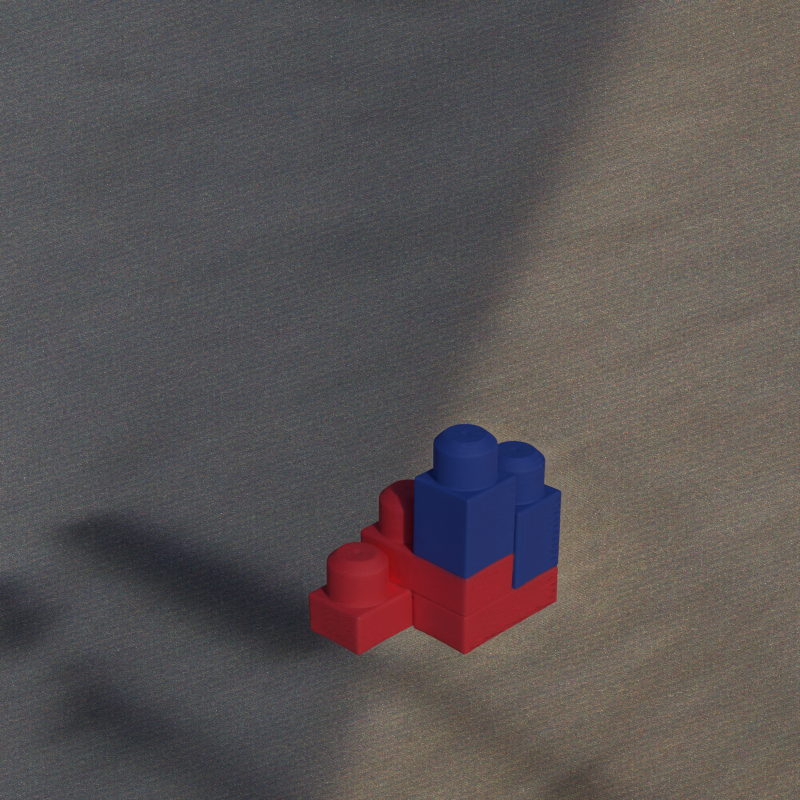} 
        &\includegraphics[height=0.81in]{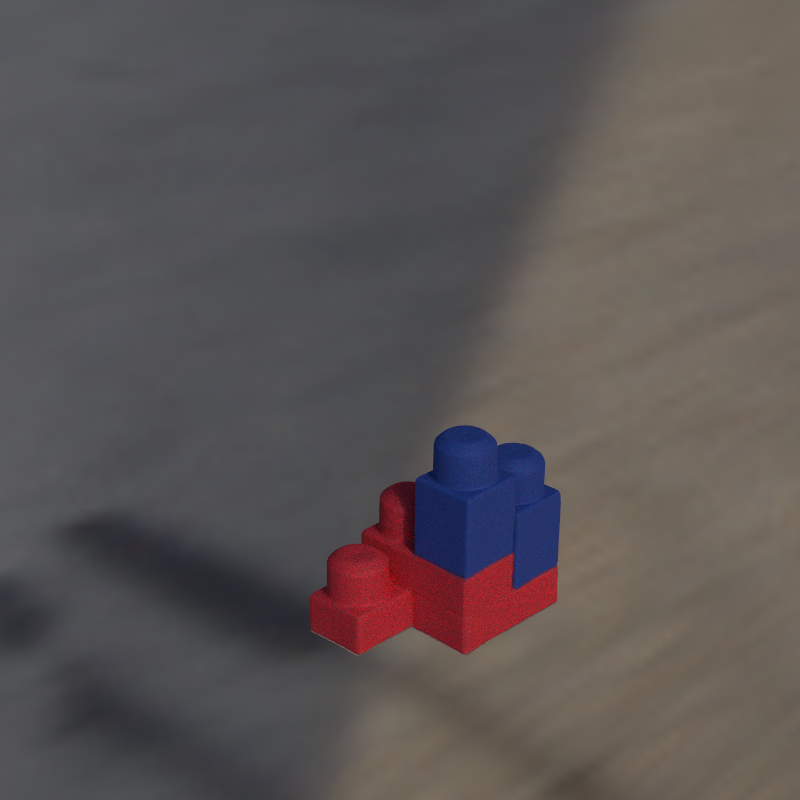} &
         \includegraphics[height=0.81in]{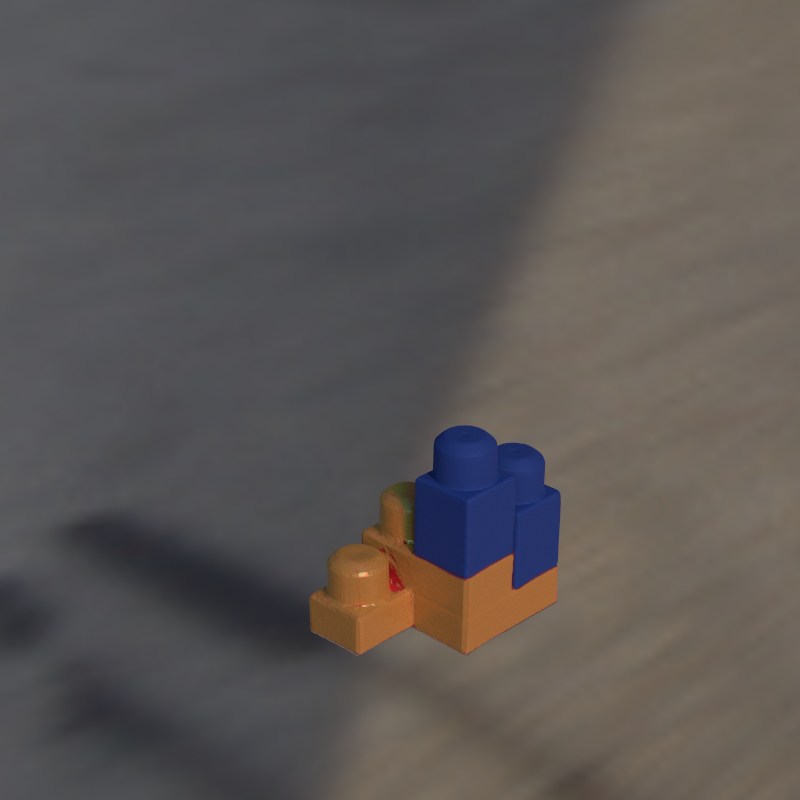}&\includegraphics[height=0.81in]{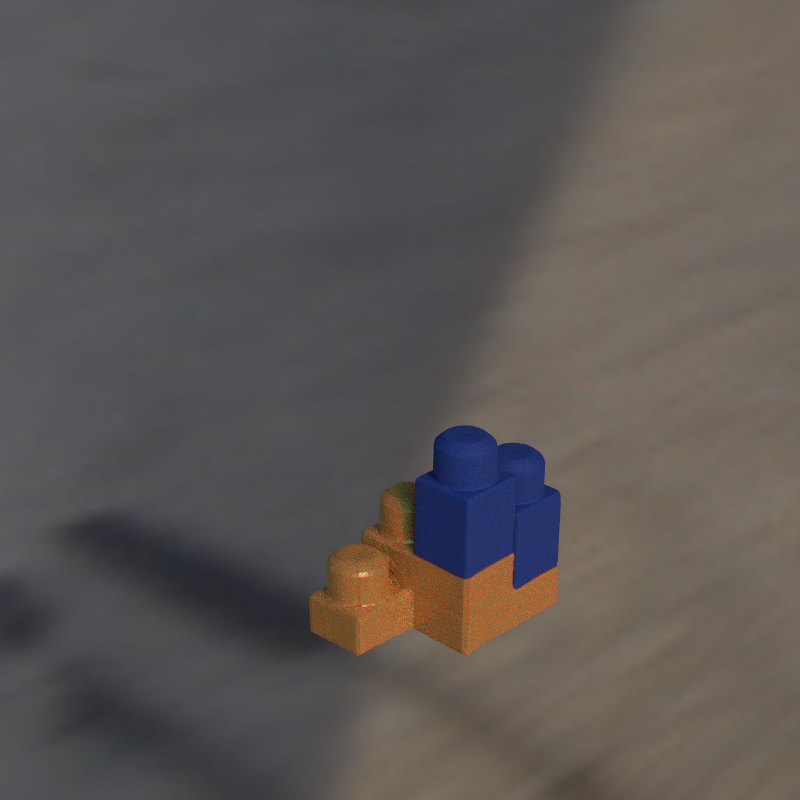}&\includegraphics[height=0.81in]{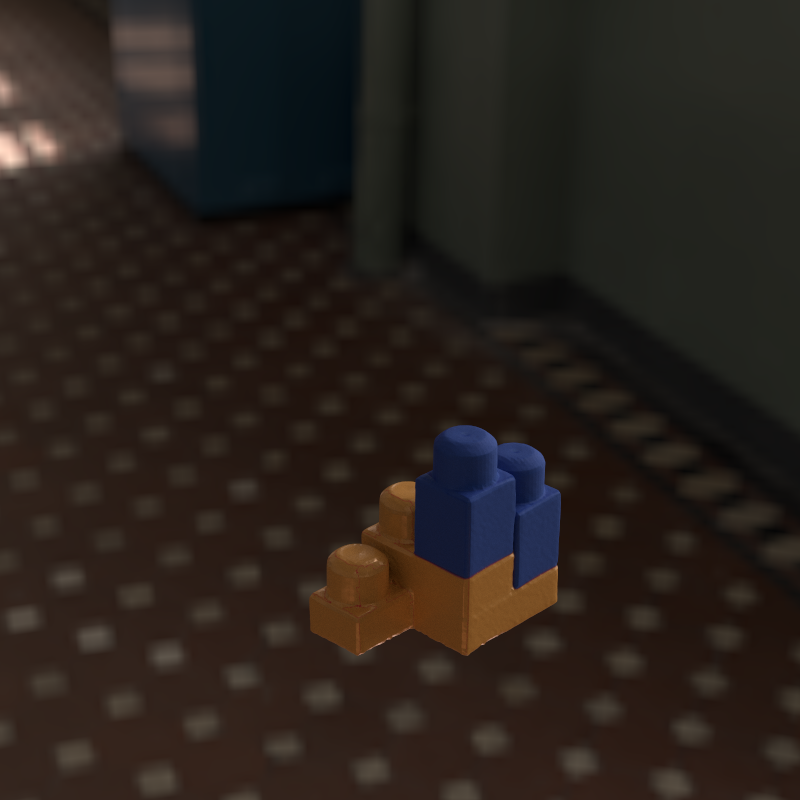}&\includegraphics[height=0.81in]{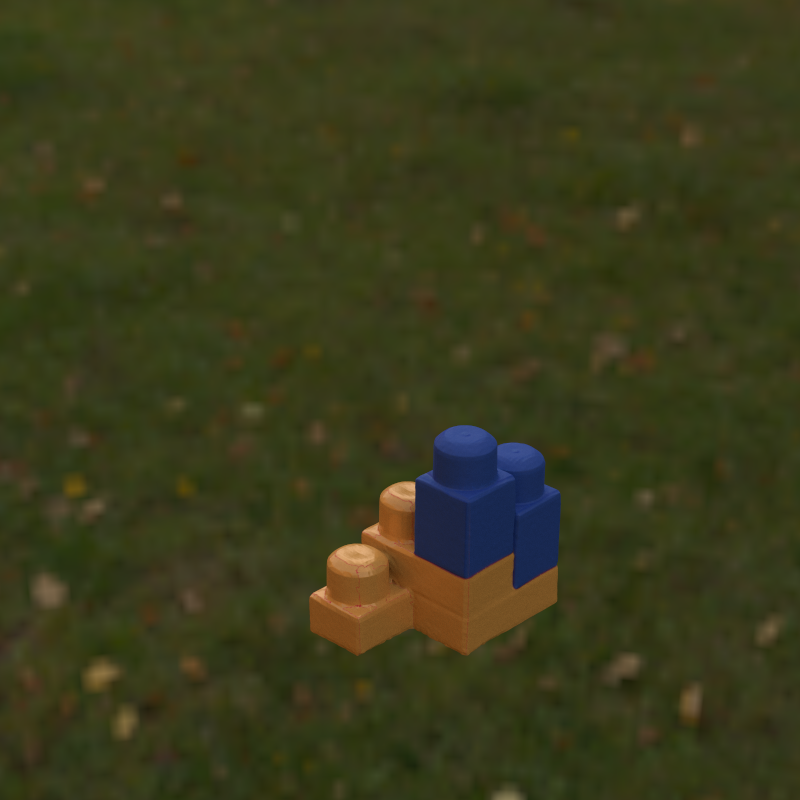}
        
\\    \includegraphics[height=0.81in]{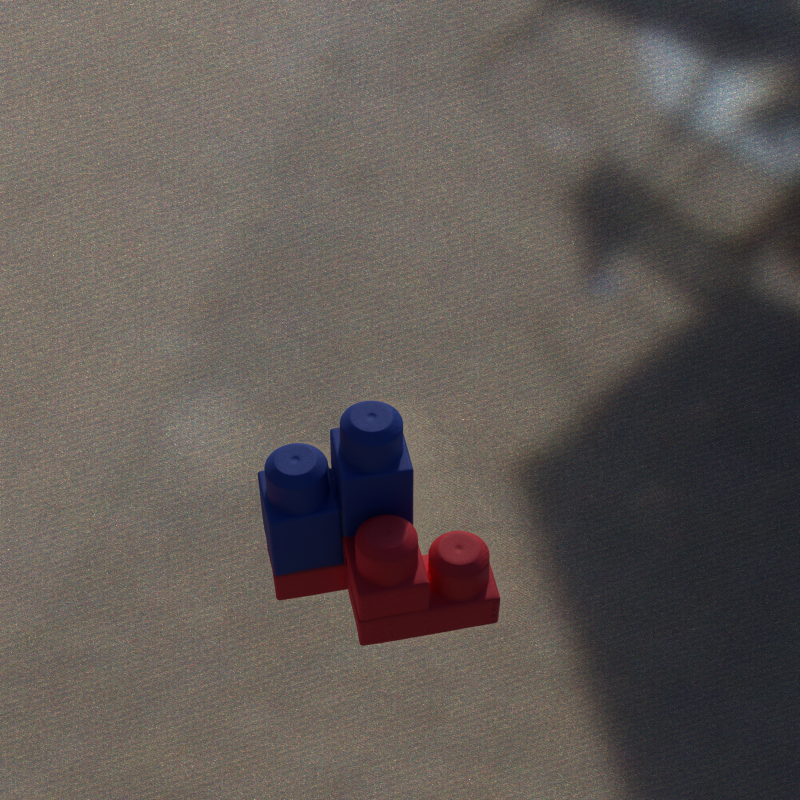} 
&\includegraphics[height=0.81in]{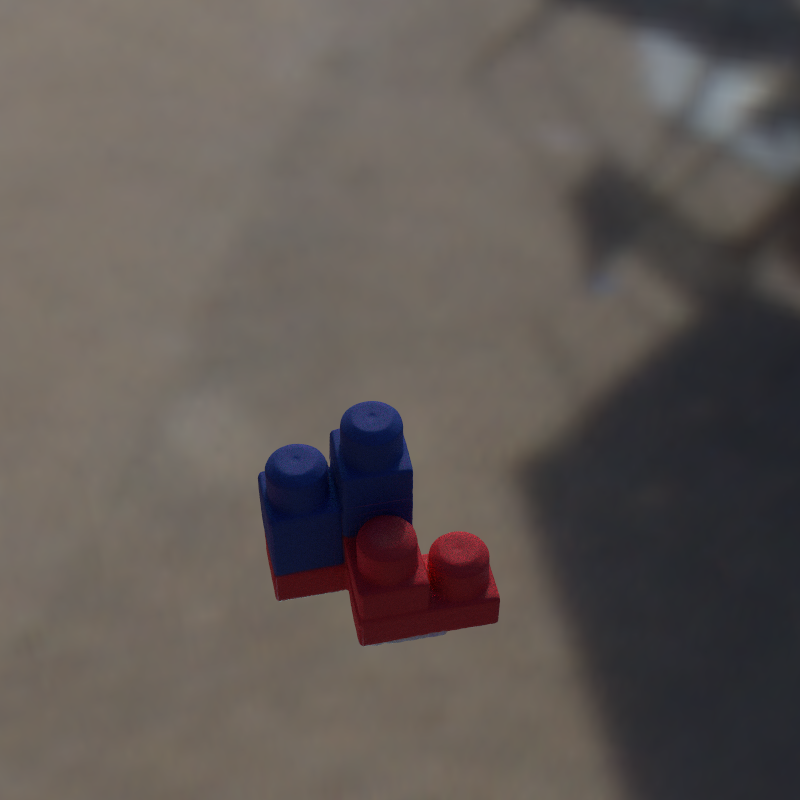}&
 \includegraphics[height=0.81in]{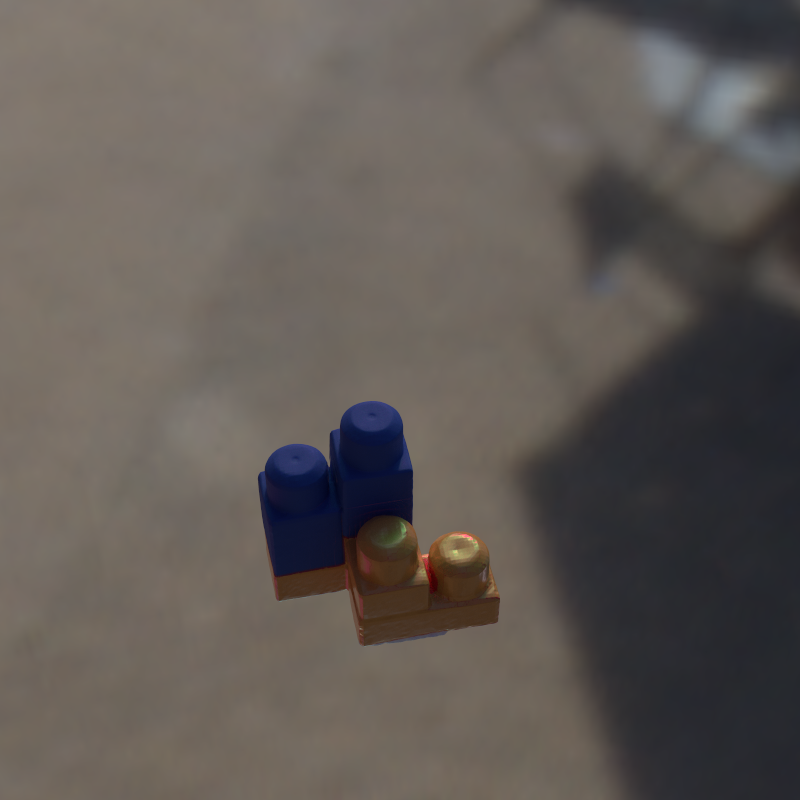}&\includegraphics[height=0.81in]{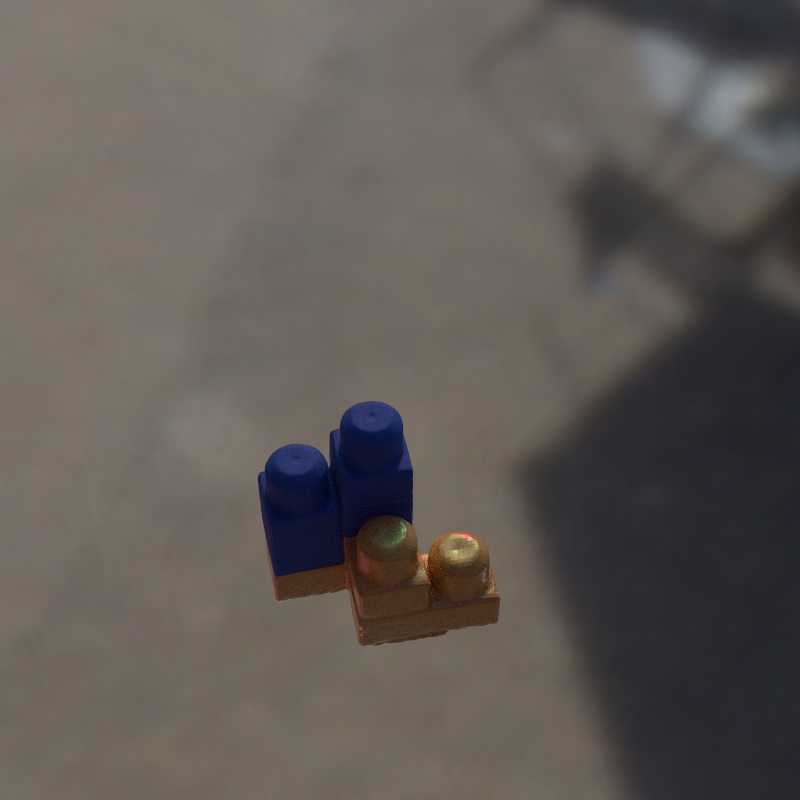}&\includegraphics[height=0.81in]{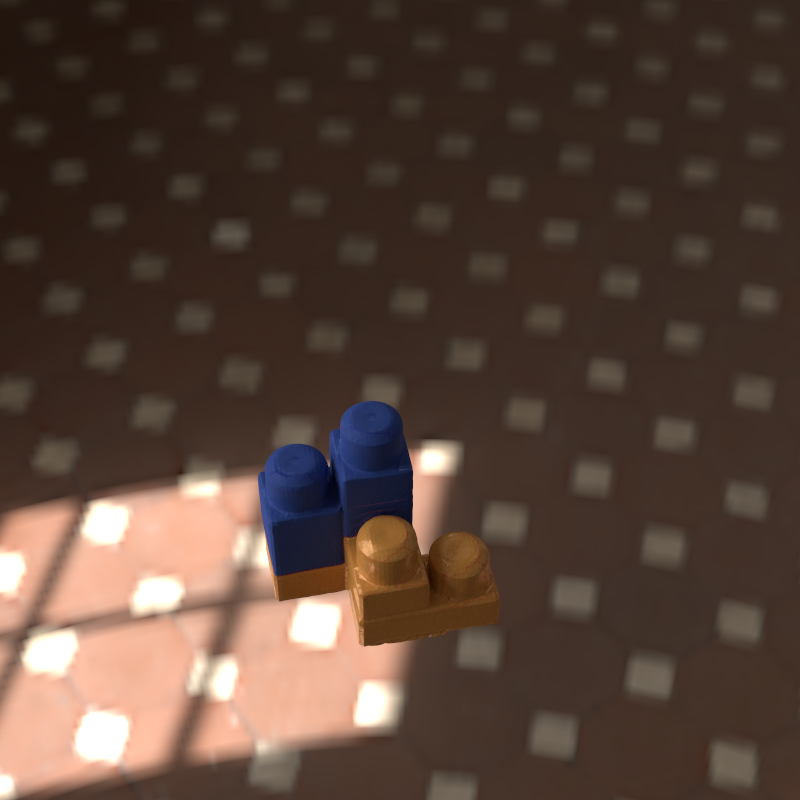}&\includegraphics[height=0.81in]{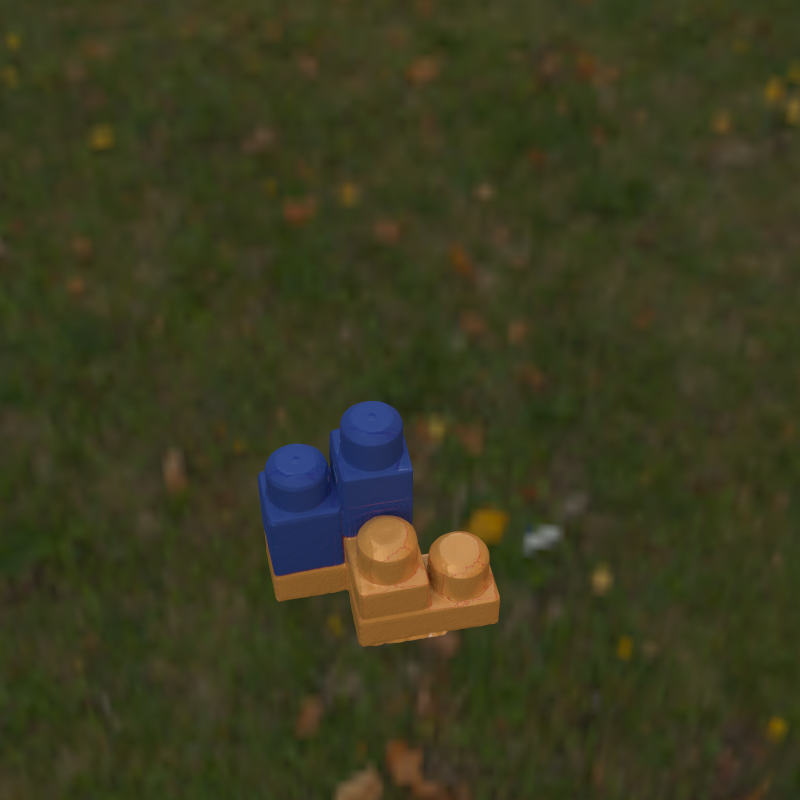}
      \end{tabular}
    \caption{Material editing and relighting on the DTC-Synthetic red--blue block. Each row shows one viewpoint. Editing~1 uses material-group lookup, and Editing~2 uses seed-guided graph propagation. The last two columns show the edited block under different environment maps.}
    
    \label{fig:performance}
\end{figure*}

\begin{figure*}[!t]
    \centering
    \setlength{\tabcolsep}{0.035cm}
    \begin{tabular}{@{}cccccc@{}}
        Photograph & Reconstruction & Editing 1 & Editing 2 & Relighting A & Relighting B \\
    \includegraphics[height=0.81in]{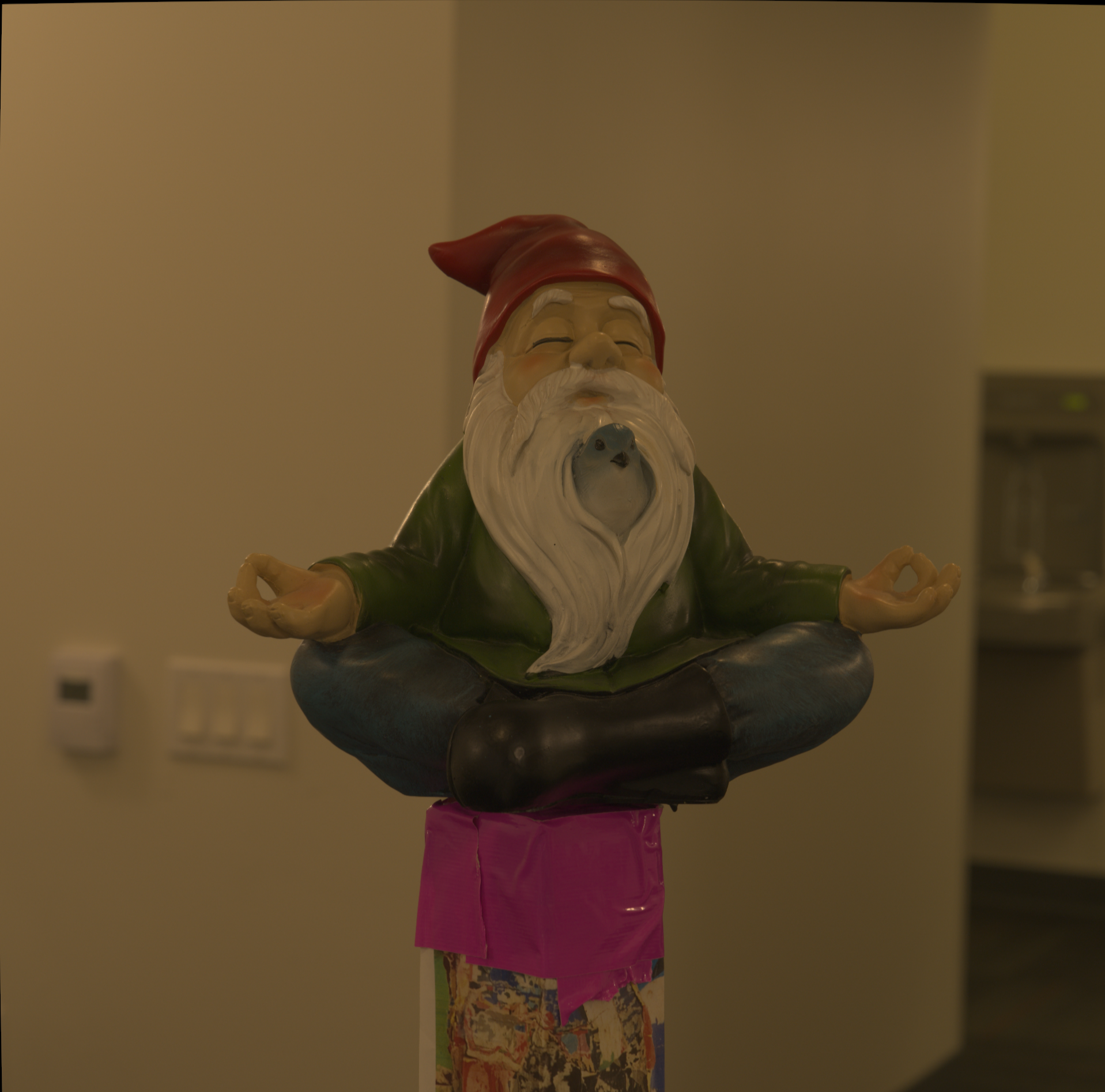}  
    &\includegraphics[height=0.81in]{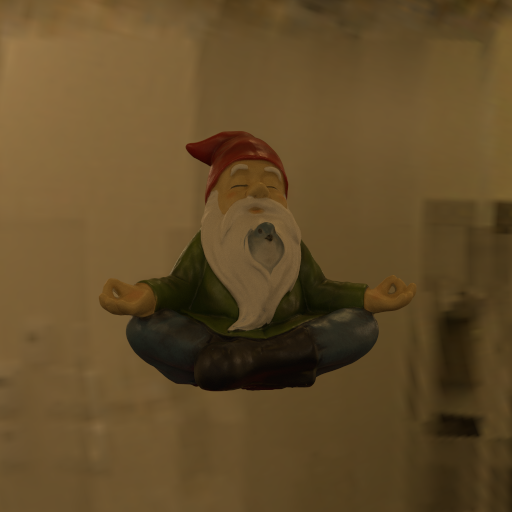}& \includegraphics[height=0.81in]{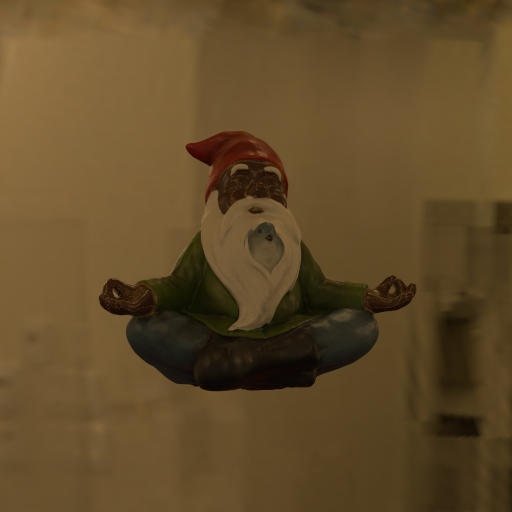} &\includegraphics[height=0.81in]{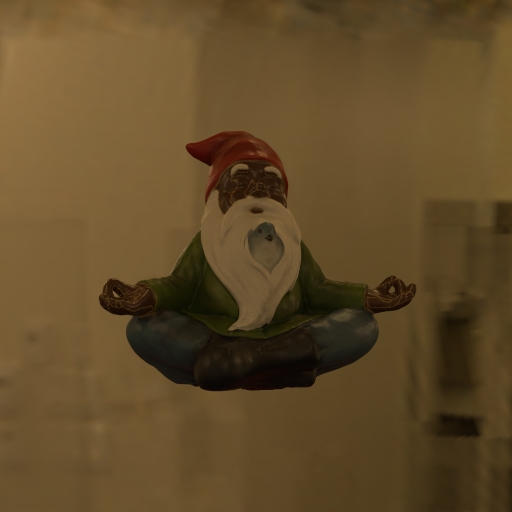}&\includegraphics[height=0.81in]{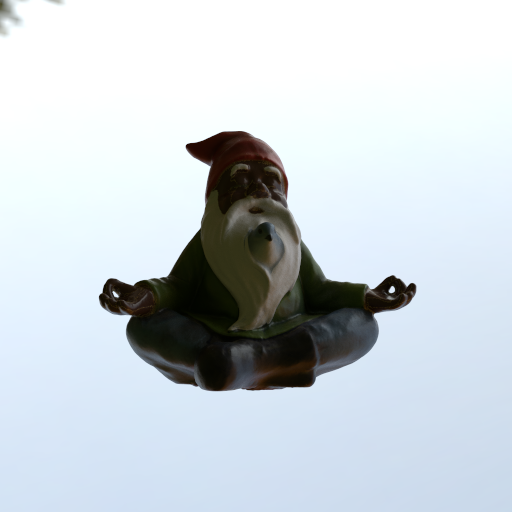}&\includegraphics[height=0.81in]{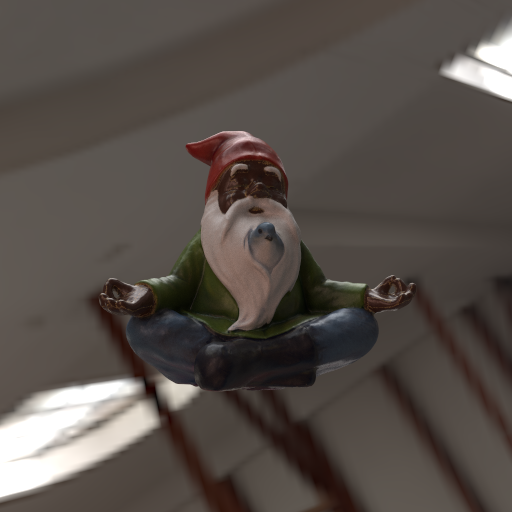}
      
        \\   \includegraphics[height=0.81in]{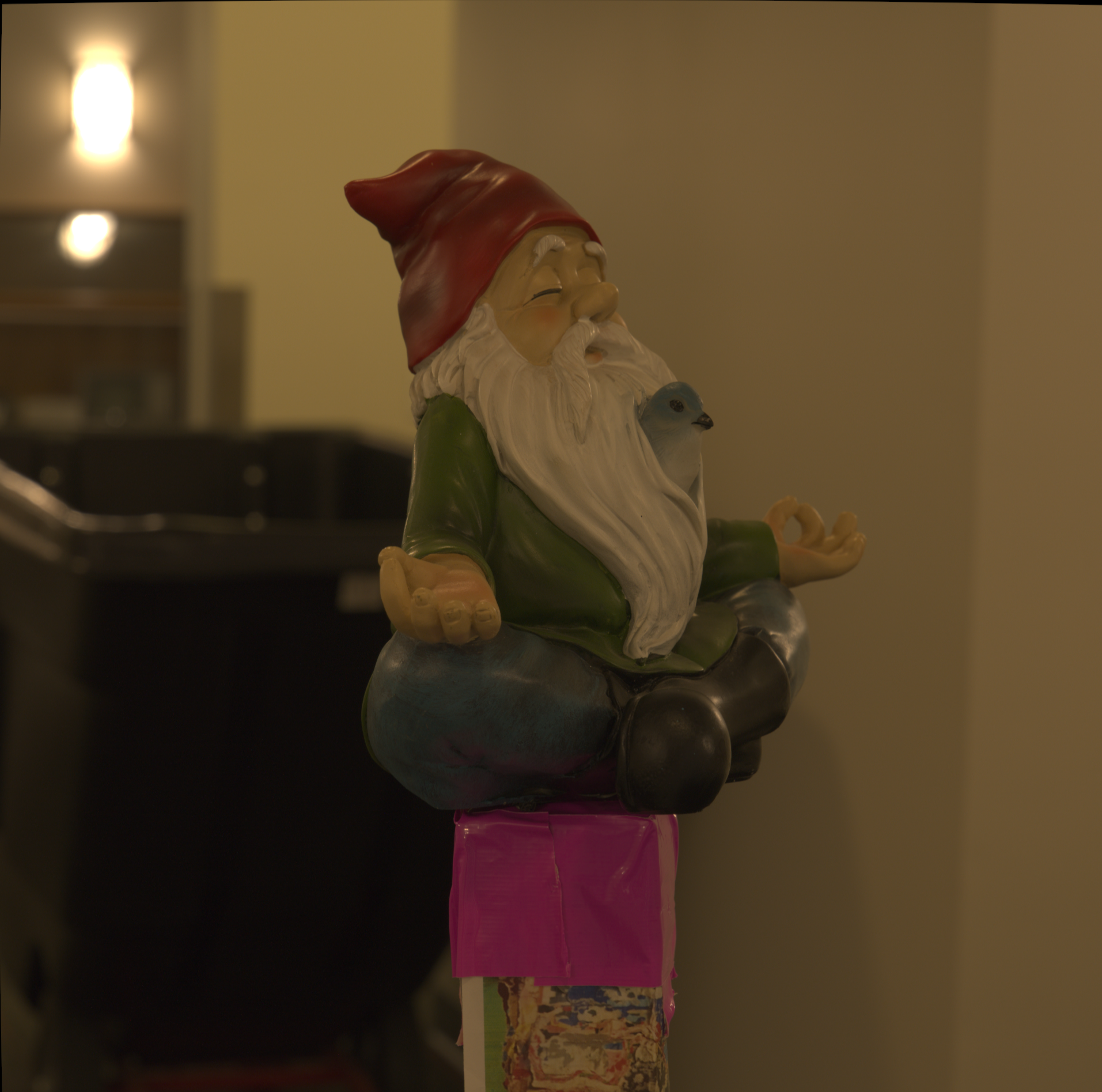} 
        &\includegraphics[height=0.81in]{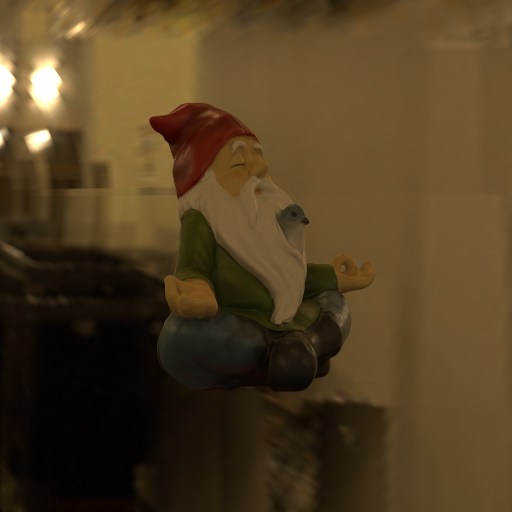}
        & \includegraphics[height=0.81in]{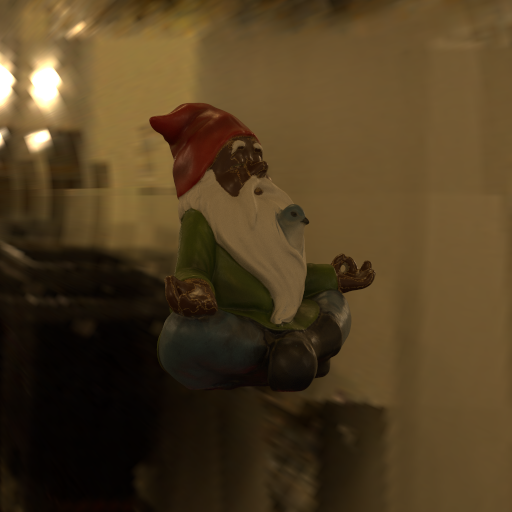}&\includegraphics[height=0.81in]{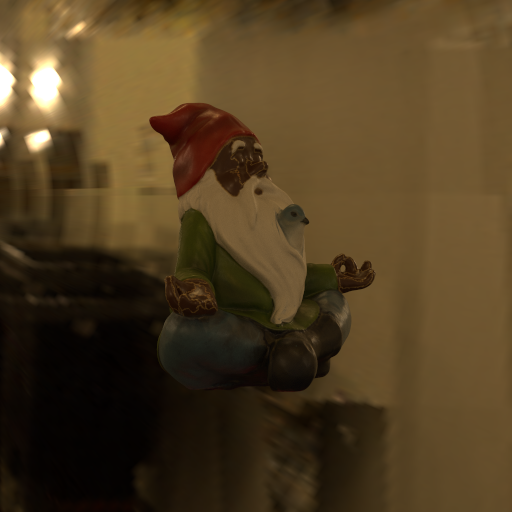}&\includegraphics[height=0.81in]{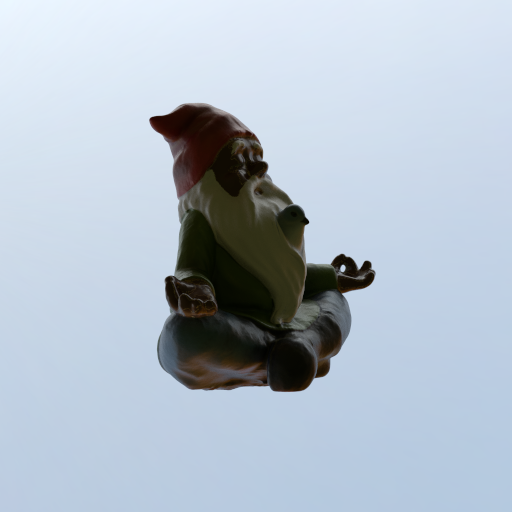}&\includegraphics[height=0.81in]{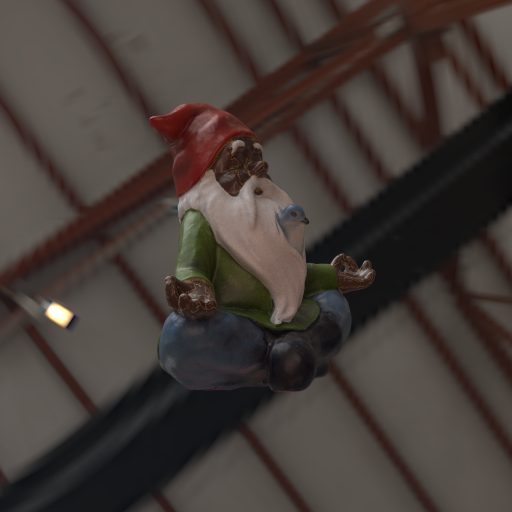}
        
\\    \includegraphics[height=0.81in]{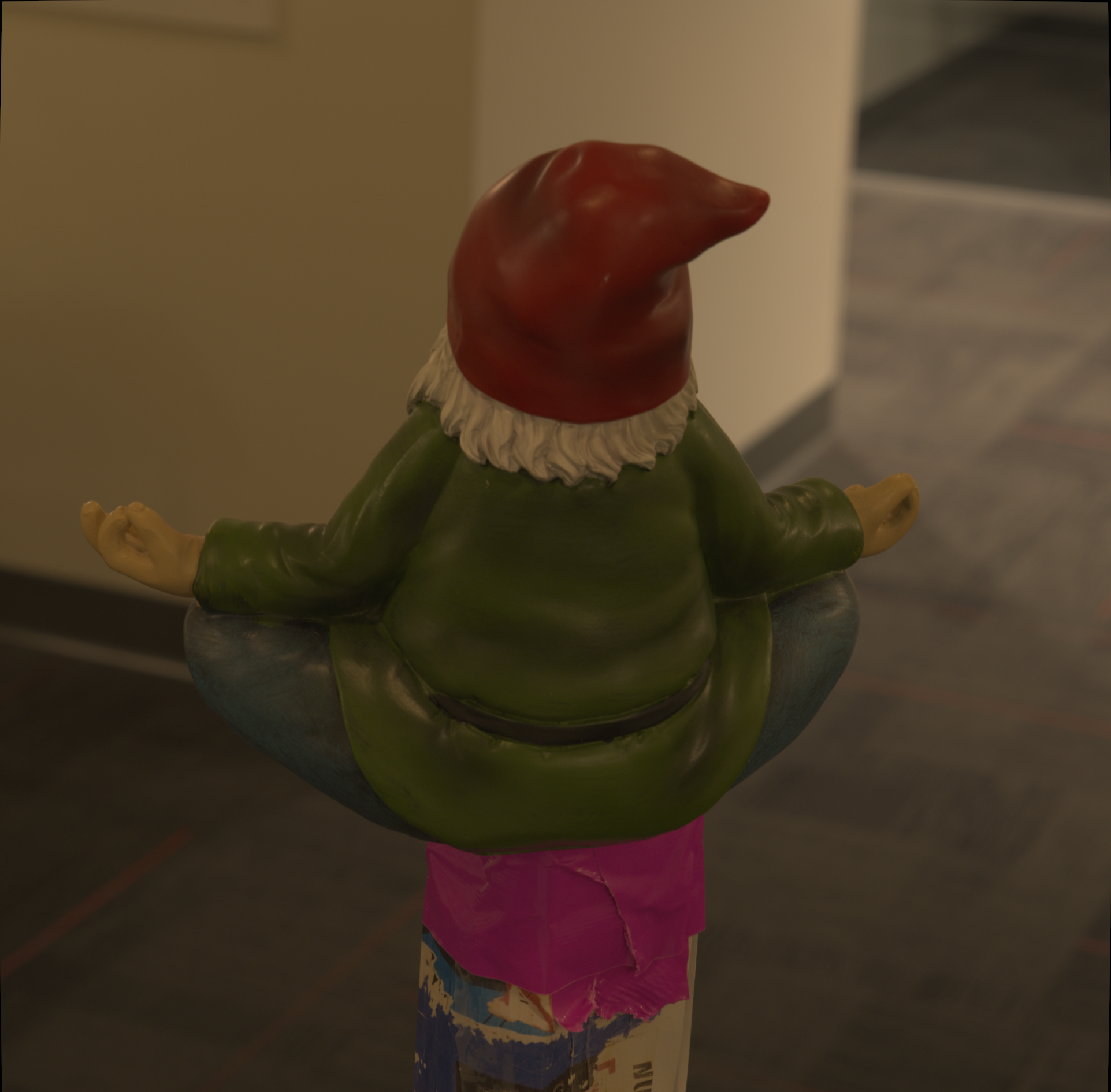} & \includegraphics[height=0.81in]{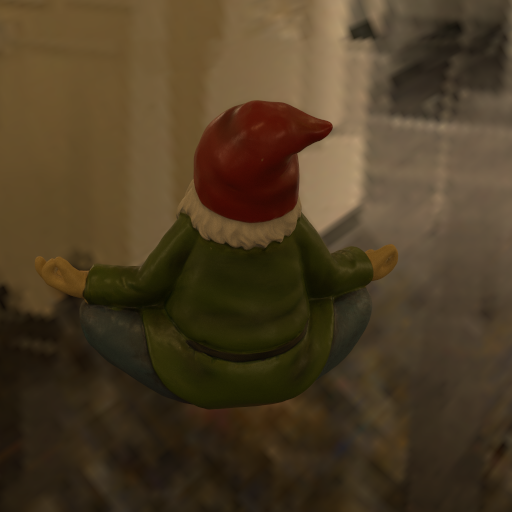}  
&\includegraphics[height=0.81in]{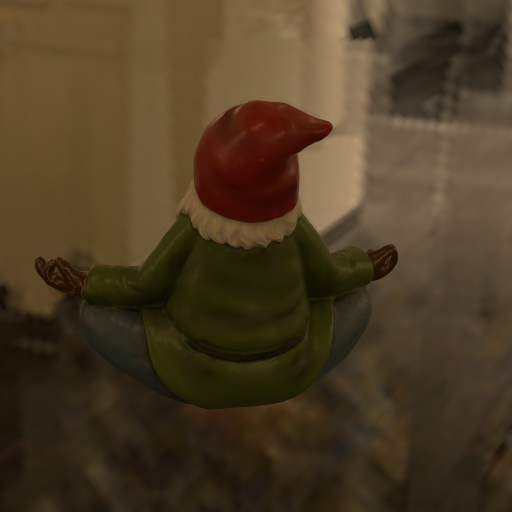}&\includegraphics[height=0.81in]{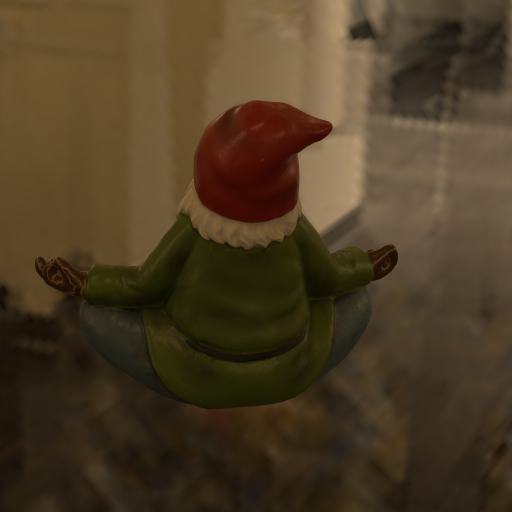}&\includegraphics[height=0.81in]{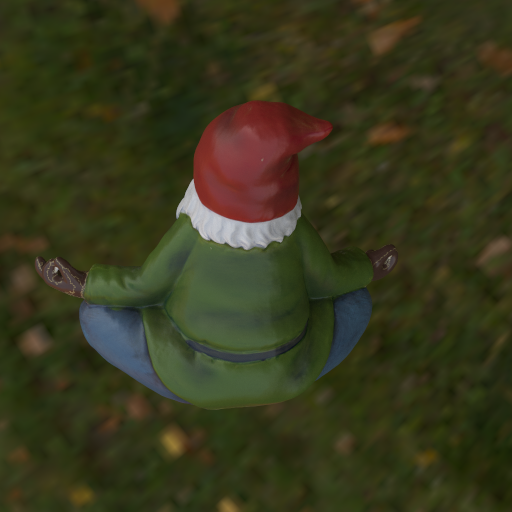}&\includegraphics[height=0.81in]{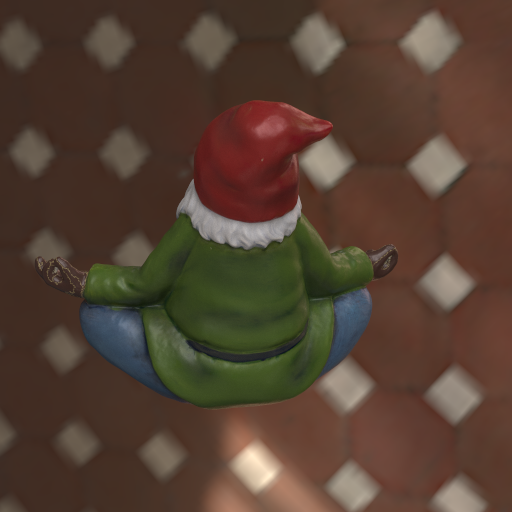}
 \end{tabular}
    \caption{Material editing and relighting on the Stanford-ORB gnome. Each row shows one viewpoint. Editing~1 and Editing~2 show edits to parts of the painted face and hands using material-group lookup and seed-guided graph propagation, respectively. The last two columns show the edited gnome under different environment maps.}
    \label{fig:sample_number}
\end{figure*}

\autoref{fig:performance} and \autoref{fig:sample_number}
show the edited block and gnome from multiple viewpoints. Each row
shows the reference image, the reconstruction before editing, and
the results of editing with each selection method. The final two
columns show the edited asset under different environment maps.


\section{Discussion}
\label{sec:limitations}

The effectiveness of our framework depends on reconstruction
quality, material grouping granularity, and the range of
appearances the model can represent.

\noindent\textbf{Capture and reconstruction.}
Our framework assumes calibrated cameras, a static object, and
approximately constant illumination across input views. Variations
in exposure, white balance, or illumination can introduce
inconsistencies that compromise inverse rendering. The ambiguity
between reflectance and illumination allows different combinations
of material and lighting parameters to explain similar
observations~\cite{sun2023neuralpbir,ling2026diffusion}.
Because we hold geometry fixed during material optimisation,
reconstruction errors may affect the recovered material parameters
and, in turn, material selection, particularly near surface
boundaries. Radiometric calibration, more comprehensive view
coverage, and improved geometry reconstruction could mitigate
these limitations.

\noindent\textbf{Material grouping.}
Precomputing groups reduces online selection costs and limits
selection flexibility to the available groups. Grouping quality
depends on the recovered material parameters and the chosen
similarity tolerances. Clustering may merge distinct materials
with similar recovered reflectance properties or split a single
material whose properties vary across the surface. The shared UV
representation keeps selections consistent across views even if
a group differs from the user's intended region. Incorrect
assignments can therefore cause unintended edits, including on
disconnected surface components. Future extensions could use
uncertainty-aware grouping, adaptive similarity tolerances, or
interactive group refinement to accommodate more complex material
distributions.

\noindent\textbf{Appearance and editing scope.}
Our formulation supports edits to base colour, metallicity, and
roughness on fixed geometry and assumes opaque, isotropic
reflection under distant illumination. Modelling transmission,
anisotropic reflection, subsurface scattering, or near-field
illumination would require extending the material and lighting
models. Direct parameter replacement may also suppress fine-scale
texture variations, motivating detail-preserving transformations.
Edits are localised in the shared UV domain. Through indirect light
transport, they can affect appearance beyond the projected
selection mask.



\section{Conclusion}
\label{sec:conclusion}

We presented a framework for view-consistent 3D material
selection and editing from calibrated multi-view images.
Our approach uses recovered PBR parameters as both
editable surface attributes and physically motivated
descriptors for material grouping.
We compute reusable material groups in the shared UV atlas
before interaction. A single click then selects all surface
regions in the corresponding group, including spatially
disconnected and occluded regions.

Quantitative comparisons across three prepared assets
demonstrate competitive selection accuracy, with mean IoU
values ranging from $95.78\%$ to $99.29\%$ and online
click-to-mask latencies of $1.56$--$1.72$\,ms.
The descriptor ablation on the photographed gnome shows
that incorporating metallicity and roughness alongside
recovered base colour improves selection accuracy at a fixed
group count, including in views that occlude the clicked
surface point.
Qualitative results illustrate consistent material editing
across viewpoints and relighting under novel illumination.

\newcommand{\etalchar}[1]{$^{#1}$}


\begin{thebibliography}{\uppercase{GVFG{\etalchar{*}}25}}

\bibitem[FGG{\etalchar{*}}26]{fischer2024sama}
\textsc{Fischer M., Georgiev I., Groueix T., Kim V.~G., Ritschel T.,
  Deschaintre V.}:
\newblock {SAMa}: Material-aware {3D} selection and segmentation.
\newblock In \emph{2026 International Conference on 3D Vision (3DV)} (2026),
  IEEE, pp.~1812--1822.
\newblock \href {https://doi.org/10.1109/3DV69130.2026.00172}
  {\path{doi:10.1109/3DV69130.2026.00172}}.

\bibitem[GVFG{\etalchar{*}}25]{guerreroviu2025finegrained}
\textsc{Guerrero-Viu J., Fischer M., Georgiev I., Garces E., Gutierrez D.,
  Masia B., Deschaintre V.}:
\newblock Fine-grained spatially varying material selection in images.
\newblock \emph{ACM Transactions on Graphics 44}, 6 (Dec. 2025), 185:1--185:11.
\newblock \href {https://doi.org/10.1145/3763332} {\path{doi:10.1145/3763332}}.

\bibitem[JSR{\etalchar{*}}22]{Mitsuba3}
\textsc{Jakob W., Speierer S., Roussel N., Nimier-David M., Vicini D., Zeltner
  T., Nicolet B., Crespo M., Leroy V., Zhang Z.}:
\newblock {Mitsuba} 3 renderer, 2022.
\newblock Version 3.1.1.
\newblock URL: \url{https://mitsuba-renderer.org}.

\bibitem[KHK{\etalchar{*}}26]{youwang2026extractingneuralmaterialsmultiview}
\textsc{Kim Y., Hasselgren J., Kocsis P., Weidlich A., Oh T.-H., Munkberg J.}:
\newblock Extracting neural materials from multi-view images, 2026.
\newblock \href {http://arxiv.org/abs/2606.26715} {\path{arXiv:2606.26715}}.

\bibitem[KHM{\etalchar{*}}24]{noauthor_deep_nodate}
\textsc{Kavoosighafi B., Hajisharif S., Miandji E., Baravdish G., Cao W., Unger
  J.}:
\newblock Deep {SVBRDF} acquisition and modelling: A survey.
\newblock \emph{Computer Graphics Forum 43}, 6 (2024), e15199.
\newblock \href {https://doi.org/10.1111/cgf.15199}
  {\path{doi:10.1111/cgf.15199}}.

\bibitem[KHN26]{kocsis2026iif}
\textsc{Kocsis P., H{\"o}llein L., Nie{\ss}ner M.}:
\newblock Intrinsic image fusion for multi-view {3D} material reconstruction.
\newblock In \emph{Proceedings of the IEEE/CVF Conference on Computer Vision
  and Pattern Recognition (CVPR)} (June 2026), pp.~22571--22580.
\newblock URL: \url{https://peter-kocsis.github.io/IntrinsicImageFusion/}.

\bibitem[KSN24]{kocsis2024iid}
\textsc{Kocsis P., Sitzmann V., Nie{\ss}ner M.}:
\newblock Intrinsic image diffusion for indoor single-view material estimation.
\newblock In \emph{Proceedings of the IEEE/CVF Conference on Computer Vision
  and Pattern Recognition (CVPR)} (June 2024), pp.~5198--5208.
\newblock \href {https://doi.org/10.1109/CVPR52733.2024.00497}
  {\path{doi:10.1109/CVPR52733.2024.00497}}.

\bibitem[KZY{\etalchar{*}}23]{kuang2023stanfordorb}
\textsc{Kuang Z., Zhang Y., Yu H.-X., Agarwala S., Wu S., Wu J.}:
\newblock {Stanford-ORB}: A real-world {3D} object inverse rendering benchmark.
\newblock In \emph{Advances in Neural Information Processing Systems} (2023),
  vol.~36.
\newblock URL: \url{https://stanfordorb.github.io/}.

\bibitem[LCY{\etalchar{*}}24]{10.1145/3641519.3657472}
\textsc{Luo J., Ceylan D., Yoon J.~S., Zhao N., Philip J., Fr\"{u}hst\"{u}ck
  A., Li W., Richardt C., Wang T.~Y.}:
\newblock {IntrinsicDiffusion}: Joint intrinsic layers from latent diffusion
  models.
\newblock In \emph{ACM SIGGRAPH 2024 Conference Papers} (New York, NY, USA,
  2024), SIGGRAPH '24, Association for Computing Machinery, pp.~1--11.
\newblock \href {https://doi.org/10.1145/3641519.3657472}
  {\path{doi:10.1145/3641519.3657472}}.

\bibitem[LGL{\etalchar{*}}25]{DiffusionRenderer}
\textsc{Liang R., Gojcic Z., Ling H., Munkberg J., Hasselgren J., Lin C.-H.,
  Gao J., Keller A., Vijaykumar N., Fidler S., Wang Z.}:
\newblock {Diffusion Renderer}: Neural inverse and forward rendering with video
  diffusion models.
\newblock In \emph{Proceedings of the IEEE/CVF Conference on Computer Vision
  and Pattern Recognition (CVPR)} (June 2025), pp.~26069--26080.
\newblock \href {https://doi.org/10.1109/CVPR52734.2025.02428}
  {\path{doi:10.1109/CVPR52734.2025.02428}}.

\bibitem[LPD{\etalchar{*}}25]{litman2025materialfusion}
\textsc{Litman Y., Patashnik O., Deng K., Agrawal A., Zawar R., De~la Torre F.,
  Tulsiani S.}:
\newblock {MaterialFusion}: Enhancing inverse rendering with material diffusion
  priors.
\newblock In \emph{2025 International Conference on 3D Vision (3DV)} (2025),
  pp.~802--812.
\newblock \href {https://doi.org/10.1109/3DV66043.2025.00079}
  {\path{doi:10.1109/3DV66043.2025.00079}}.

\bibitem[LWXZ26]{ling2026diffusion}
\textsc{Ling J., Wu L., Xu F., Zhao S.}:
\newblock Diffusion-based material regularization for physics-based inverse
  rendering.
\newblock In \emph{European Conference on Computer Vision (ECCV)} (2026).
\newblock \href {http://arxiv.org/abs/2606.31065} {\path{arXiv:2606.31065}}.

\bibitem[PDK{\etalchar{*}}26]{park2026maoam}
\textsc{Park J., Deschaintre V., Kuen J., Liu K., Georgiev I., Singh K.~K., Lee
  Y.~J., Fischer M.}:
\newblock {MAOAM}: Unified object and material selection with vision-language
  models.
\newblock In \emph{ACM SIGGRAPH 2026 Conference Papers} (2026), ACM.
\newblock \href {https://doi.org/10.1145/3799902.3811186}
  {\path{doi:10.1145/3799902.3811186}}.

\bibitem[SCL{\etalchar{*}}23]{sun2023neuralpbir}
\textsc{Sun C., Cai G., Li Z., Yan K., Zhang C., Marshall C., Huang J.-B., Zhao
  S., Dong Z.}:
\newblock {Neural-PBIR} reconstruction of shape, material, and illumination.
\newblock In \emph{Proceedings of the IEEE/CVF International Conference on
  Computer Vision} (2023).
\newblock URL: \url{https://neural-pbir.github.io/}, \href
  {http://arxiv.org/abs/2304.13445} {\path{arXiv:2304.13445}}, \href
  {https://doi.org/10.1109/ICCV51070.2023.01654}
  {\path{doi:10.1109/ICCV51070.2023.01654}}.

\bibitem[SJL{\etalchar{*}}24]{sharma2023alchemistparametriccontrolmaterial}
\textsc{Sharma P., Jampani V., Li Y., Jia X., Lagun D., Durand F., Freeman B.,
  Matthews M.}:
\newblock {Alchemist}: Parametric control of material properties with diffusion
  models.
\newblock In \emph{Proceedings of the IEEE/CVF Conference on Computer Vision
  and Pattern Recognition (CVPR)} (June 2024), pp.~24130--24141.
\newblock \href {https://doi.org/10.1109/CVPR52733.2024.02278}
  {\path{doi:10.1109/CVPR52733.2024.02278}}.

\bibitem[SPG{\etalchar{*}}23]{10.1145/3592390}
\textsc{Sharma P., Philip J., Gharbi M., Freeman B., Durand F., Deschaintre
  V.}:
\newblock {Materialistic}: Selecting similar materials in images.
\newblock \emph{ACM Transactions on Graphics 42}, 4 (July 2023), 154:1--154:14.
\newblock \href {https://doi.org/10.1145/3592390} {\path{doi:10.1145/3592390}}.

\bibitem[WTC{\etalchar{*}}26]{wang2026materialist}
\textsc{Wang L., Tran D.~M., Cui R., TG T., Dahl A.~B., Bigdeli S.~A., Frisvad
  J.~R., Chandraker M.}:
\newblock {Materialist}: Physically based editing using single-image inverse
  rendering.
\newblock \emph{International Journal of Computer Vision 134}, 6 (2026).
\newblock Article 267.
\newblock \href {https://doi.org/10.1007/s11263-026-02833-z}
  {\path{doi:10.1007/s11263-026-02833-z}}.

\bibitem[WZL{\etalchar{*}}26]{wu2026matmart}
\textsc{Wu X., Zhu P., Lyu J., Liu X., Guo J., Guo Y., Xu W., Lyu C.}:
\newblock {MatMart}: Material reconstruction of {3D} objects via diffusion.
\newblock In \emph{Proceedings of the IEEE/CVF Conference on Computer Vision
  and Pattern Recognition (CVPR)} (June 2026).
\newblock URL: \url{https://arxiv.org/abs/2511.18900}, \href
  {http://arxiv.org/abs/2511.18900} {\path{arXiv:2511.18900}}.

\bibitem[ZDG{\etalchar{*}}24]{zeng_rgbx_2024}
\textsc{Zeng Z., Deschaintre V., Georgiev I., Hold-Geoffroy Y., Hu Y., Luan F.,
  Yan L.-Q., Ha\v{s}an M.}:
\newblock {RGB}$\leftrightarrow${X}: Image decomposition and synthesis using
  material- and lighting-aware diffusion models.
\newblock In \emph{ACM SIGGRAPH 2024 Conference Papers} (New York, NY, USA,
  2024), SIGGRAPH '24, Association for Computing Machinery, pp.~1--11.
\newblock \href {https://doi.org/10.1145/3641519.3657445}
  {\path{doi:10.1145/3641519.3657445}}.

\bibitem[ZSH{\etalchar{*}}22]{zhang2022invrender}
\textsc{Zhang Y., Sun J., He X., Fu H., Jia R., Zhou X.}:
\newblock Modeling indirect illumination for inverse rendering.
\newblock In \emph{Proceedings of the IEEE/CVF Conference on Computer Vision
  and Pattern Recognition (CVPR)} (2022).
\newblock URL:
  \url{https://openaccess.thecvf.com/content/CVPR2022/papers/Zhang_Modeling_Indirect_Illumination_for_Inverse_Rendering_CVPR_2022_paper.pdf}.

\end{thebibliography}
\end{document}